\documentclass[a4paper,12pt]{extarticle}
\usepackage{amsthm, amsmath, amsfonts, amssymb}
\usepackage{natsci}
\setdefaultlanguage[variant=british]{english}
\usepackage{apacite}
\usepackage{natbib}
\usepackage{graphicx}
\usepackage{color}
\usepackage{tikz}
\usepackage{mdframed}
\usepackage{caption}
\usepackage{xcolor}
\usepackage{verbatim}
\usepackage{pgfplots}
\pgfplotsset{width=10cm,compat=1.9}
\DeclareCaptionType{mycapequ}[][List of equations]

\providecommand{\keywords}[1]
{
  \small	
  \textbf{\textit{Keywords---}} #1
}
\graphicspath{ {figures/} }
\definecolor{amber}{RGB}{100,74.9,0}
\definecolor{navy}{RGB}{0,0,50.2}
\definecolor{emerald}{RGB}{80,200,120}
\definecolor{coral}{RGB}{255,127,80}
\definecolor{thatch}{RGB}{182,157,152}

\newcommand{\trueu}{u^\ast}
\newcommand{\misu}{\hat{u}}

\newcommand{\divider}{\par\medskip\noindent\rule{\linewidth}{0.4pt}\medskip\par}

\theoremstyle{plain} 

\newtheorem{proposition}{Proposition}
\newtheorem{result}{Result}
\newtheorem{corollary}{Corollary}
\newtheorem{lemma}{Lemma}
\newtheorem{assumption}{Assumption}
\newtheorem{defn}{Definition}
\newtheorem{example}{Example}
\newtheorem{remark}{Remark}

\begin{document}

\begin{center}
    \large Monopoly Pricing when Consumers Use a Misspecified Model
            
    \vspace{0.4cm}
    \textbf{Wong Pak Wing Parco}
       
    \vspace{0.9cm}
\end{center}

\begin{abstract}
Consumers often evaluate product quality using a misspecified utility model and learn from market feedback. I study a monopolist's screening problem in which consumers' beliefs are determined by a Berk--Nash fit under vanishing experimentation, while the monopolist chooses prices based on the worst equilibrium payoff. Misspecification can make pooling on the low-quality product optimal and raise profit above the correctly specified benchmark. The examples show how the perceived incentive-compatible markup and the dispersion of perceived utility across equilibrium purchases shape profit.
\end{abstract}


\vspace{15mm}

\newpage
\section{Introduction}

Although people learn from their past buying experiences, they often find it difficult to predict how much satisfaction a new product will actually bring. Consider a gaming laptop: while 16GB of RAM is clearly more than 8GB, it is much less obvious how much extra satisfaction the additional memory provides. A consumer may therefore rely on a \textbf{misspecified model}, such as believing that doubling quality roughly doubles satisfaction, even though the upgrade may make almost no difference to them. Consumers may therefore understand product quality while \textbf{misunderstanding how quality translates into utility}.

Learning from experience does not necessarily correct such misspecification. Consumers observe the satisfaction generated by products that are actually purchased, either from their own experience or from the feedback of others. However, they do not observe the relevant counterfactual: how satisfied the same consumer would have been with a different product. As a result, a misspecified model may continue to fit observed experience reasonably well while giving incorrect predictions for unchosen alternatives. What consumers learn therefore depends on what the market allows them to observe.

This dependence of learning on market outcomes changes the standard monopoly pricing problem of \cite{mussa1978monopoly}. In the classical model, the monopolist sets prices and consumers self-select according to their willingness to pay. Here, prices also affect what consumers learn: they influence which products are purchased, which in turn determines the feedback used to estimate product values. I capture this interaction using \textbf{Berk--Nash equilibrium} \citep{esponda2016berk}, where consumers choose optimally given their beliefs while those beliefs are fitted to the outcomes generated by their own choices. The monopolist therefore influences not only demand, but also the \textbf{information from which consumers form their willingness to pay}.

On the supply side, the environment \textbf{remains close to the standard Mussa--Rosen screening problem}. The monopolist knows the distribution of consumer types, but not the type of any individual consumer, and produces at zero marginal cost. The main complication instead comes from the interaction between pricing and consumer learning. To rule out equilibria sustained only because some products are never tried, I allow a \textbf{vanishing amount of experimentation}, so that consumers \textbf{receive some feedback about every available product}. If multiple equilibria nevertheless survive, the monopolist evaluates each price menu by its \textbf{worst possible equilibrium payoff}. This gives a conservative test of whether the monopolist can profit from consumers' mistaken willingness to pay.

Whether misspecification benefits the monopolist depends on two distinct ways in which it changes the screening problem. The first is the \textbf{perceived incentive-compatible markup} between product qualities, which determines how much additional surplus can be extracted from high-type consumers.
The second is the \textbf{dispersion of perceived utility across consumers' equilibrium purchases}. Misspecification is more favourable to the monopolist when perceived utilities are less dispersed than their true counterparts. Together, these two forces determine whether misspecified learning raises or lowers monopoly profit relative to the correctly specified benchmark.

The role of the incentive-compatible markup becomes particularly important because it depends partly on a \textbf{counterfactual valuation}. In a separating outcome, the price premium on the high-quality product is constrained by how much a high-type consumer believes they would gain from choosing it rather than the low-quality alternative. Yet when high-type consumers purchase the high-quality product in equilibrium, their utility from the low-quality product is \textbf{never directly observed}. Misspecification can therefore affect profit by distorting not only the value of what consumers buy, but also the value of the alternatives they do not buy.

The dispersion channel instead operates through how consumers interpret the feedback they receive. When perceived utilities across equilibrium purchases are less dispersed than their true counterparts, the misspecified model tends to assign relatively more value to the lower-valued purchase. This gives the monopolist more room to charge a higher price. Thus, a misspecified model closer to \textbf{constant utility} tends to create greater scope for profitable exploitation.

A further implication is that the monopolist may benefit from limiting how much consumer experience varies across products. When different types purchase the same product, feedback is generated from a narrower range of product choices, leaving more alternative purchases counterfactual. As a result, consumers have less information about how valuable those alternatives would have been. This provides a new rationale for \textbf{pooling}: selling the same product to different consumer types may sacrifice conventional screening opportunities, but can also preserve profitable misspecification.

These mechanisms can move monopoly profit in either direction. Under some misspecified models, distorted beliefs tighten the screening problem and the monopolist earns less than under correct beliefs. Under others, misspecified learning generates sufficiently favourable perceived valuations that the monopolist earns strictly more. Most strikingly, misspecification can make \textbf{pooling on the low-quality product} optimal, even though such an allocation is weakly dominated in the correctly specified Mussa--Rosen benchmark. Thus, misspecified learning can change not only the prices charged, but also the \textbf{structure of the optimal product menu}.

This paper contributes to the literature on monopoly pricing with boundedly rational consumers by making consumers' perceived willingness to pay \textbf{endogenous to market experience}. Rather than imposing a fixed bias in valuation, consumers repeatedly fit a potentially misspecified model to the feedback generated by their equilibrium purchases. This links the Berk--Nash learning framework of \cite{esponda2016berk} to the classical screening problem and creates a feedback channel from the monopolist's pricing decision to consumers' subsequent beliefs.
The resulting distortion is therefore shaped jointly by the \textbf{misspecified model and the market outcomes it generates}.

Section 2 reviews the related literature. Section 3 presents the model, the
Berk--Nash learning process, and the equilibrium refinement. Section 4
illustrates when misspecification raises or lowers monopoly profit and derives
a result on the role of utility dispersion. Section~\ref{sec:optimal-low-quality-pooling}
gives sufficient conditions for pooling on product \(1\) to be optimal and
to outperform the correctly specified benchmark. Section~\ref{sec:conclusion}
concludes and discusses directions for further research.

\newpage
\section{Literature Review}

This paper is related first to the literature on \textbf{behavioural industrial organization}, which studies how firms respond when consumers depart from the standard rational model.
\citet{spiegler2011bounded} studies a range of pricing problems in which consumers have non-standard beliefs or preferences, while \citet{heidhues2018behavioral} provide a broader survey of how rational firms interact with consumers who make systematic mistakes when evaluating products.
A common theme in this literature is that firms may adjust prices, product design, or information provision in response to predictable consumer errors.
My paper shares this focus on monopoly pricing against non-standard consumers, but the distortion in willingness to pay is not imposed as a fixed behavioural bias.
Instead, consumers learn from market feedback through a potentially misspecified utility model, so their perceived valuations depend on the market outcomes generated in equilibrium.

The paper is also related to \textbf{behavioural contract theory}, where a principal designs contracts for agents whose decision making departs from the standard model.
\citet{koszegi2014behavioral} surveys this literature, including screening, mechanism design, and contracts designed to exploit agents' mistakes.
For example, \citet{eliaz2006contracting} study a principal facing agents who differ in their ability to anticipate future changes in their preferences.
The principal can screen these differences in sophistication and offer contracts that exploit more naive agents.
In my setting, the monopolist similarly designs a menu for consumers whose decisions may be systematically distorted, but consumers differ in their underlying valuation type rather than in their degree of sophistication.
The distortion instead comes from the model through which consumers interpret their consumption experience.

A particularly related recent contribution is \citet{clyde2025narrow}, who studies mechanism design when agents make \textbf{narrow causal inferences} in a multidimensional decision problem.
The principal chooses an incentive scheme while agents evaluate the effect of each action separately and fail to account fully for how actions across different dimensions are related.
This creates systematic misperceptions of how actions map into consequences, which the principal takes into account when designing the optimal mechanism.
The connection to my paper is that the designer faces agents with a misspecified model of the consequences of their choices.
The source of misspecification is different, however: consumers in my model misspecify how product quality and consumer type map into utility, and their beliefs are disciplined by the feedback generated through their equilibrium purchases.

Several papers in behavioural industrial organization study more directly how firms can \textbf{exploit mistaken consumers}.
\citet{heidhues2017inferior} consider consumers who neglect additional prices unless these are revealed and show that such mistakes can make inferior products particularly profitable.
More recently, \citet{ispano2023cursed} study firms' quality disclosure and pricing when consumers are ``cursed'' in the sense that they are insufficiently sceptical about undisclosed product quality.
They show that cursed consumers can be exploited even in the presence of competition, and that policies such as mandatory disclosure, third-party disclosure, or consumer education need not eliminate this exploitation.
These papers share with mine the idea that incorrect consumer inference can create profitable opportunities for firms.
In contrast, the mistake in my model concerns the utility mapping itself and evolves through learning from realized consumption feedback rather than through a fixed failure to infer hidden prices or undisclosed quality.

\citet{murooka2023adverse} provide another closely related mechanism-design perspective.
They study an adverse-selection environment in which no trade would occur with standard Bayesian-rational buyers, but buyers may instead be behavioural.
They show that any incentive-feasible mechanism inducing non-trivial trade gives the buyer a strictly negative ex-ante expected payoff, implying that trade with boundedly rational buyers necessarily exposes some behavioural types to losses.
Their result highlights the possibility that a seller can exploit deviations from rational inference in an adverse-selection environment.
My question is different: rather than asking whether behavioural trade necessarily harms consumers, I compare the monopolist's profit under misspecified learning with the correctly specified Mussa--Rosen benchmark and characterize when the distortion helps or hurts the monopolist.

Finally, our paper builds on the classical literature on monopoly pricing and quality discrimination. In the benchmark model of \citet{mussa1978monopoly}, a monopolist designs a menu of qualities and prices to screen consumers with heterogeneous valuations. We introduce misspecified consumers into this environment and study how the monopolist's menu affects not only self-selection, but also the experiences from which consumers learn their perceived utility. The learning component of the model builds directly on the \textbf{Berk--Nash equilibrium} of \citet{esponda2016berk}, which provides a framework for agents who learn while restricting attention to a misspecified set of models.
The distinctive feature of the present application is that this learning process is embedded inside a monopoly screening problem.
Prices affect consumers' product choices, those choices determine the feedback from which the misspecified model is fitted, and the resulting beliefs in turn determine willingness to pay.
The monopolist therefore responds not to a fixed behavioural distortion, but to one that is jointly determined by the misspecified model and the market behaviour it generates.

\section{The Model}

\subsection{Consumers}

There is a unit mass of consumers. Each consumer has a type
\(v\in V=\{1,2\}\). Type \(1\) constitutes a fraction
\(\lambda_1\in(0,1)\) of the population, while type \(2\) constitutes the
remaining fraction \(\lambda_2=1-\lambda_1\).

The set of possible products is \(X=\{0,1,2\}\). The product \(m=0\)
represents the outside option of no purchase, and products \(1\) and \(2\)
represent the low and high qualities, respectively. The offered menu is a
set \(M\subseteq X\) with \(0\in M\).

\subsection{Utility and Satisfaction}

The true utility of a type-\(v\) consumer from product \(m\in X\) is
\(u^*(m,v)\), where \(u^*:X\times V\rightarrow\mathbb{R}_+\).

Let \(d\in\mathbb{N}\). Consumers' subjective model is parameterized by a
nonempty, convex, and compact set \(\Theta\subseteq\mathbb{R}^d\). Each parameter \(\theta\in\Theta\)
determines a perceived utility function
\(\hat u_\theta:X\times V\rightarrow\mathbb{R}_+\). We assume that
\(\hat u_\theta(m,v)\) is continuous in \(\theta\) for every
\((m,v)\in X\times V\).

The outside option is normalized such that
\(u^*(0,v)=\hat u_\theta(0,v)=0\) for every \(v\in V\) and
\(\theta\in\Theta\). Consumers' model is misspecified if
\[
u^*\notin\left\{\hat u_\theta:\theta\in\Theta\right\}.
\]

A consumer first chooses a product \(m\) and then observes
\[
y=u^*(m,v)+\varepsilon,
\]

where \(\varepsilon\sim N(0,1)\) is independently and identically distributed
across observations. The variable \(y\) is a noisy measurement of true utility
and is interpreted as the consumer's observed satisfaction.

Consumers believe that, conditional on some \(\theta\in\Theta\), satisfaction
is generated according to
\[
y=\hat u_\theta(m,v)+\varepsilon.
\]

Thus, consumers correctly understand the distribution of the noise but may
misspecify how product quality and consumer type determine expected
satisfaction.

We impose the following restrictions on both the true utility function and
every utility function in the consumers' subjective model.

\begin{assumption}[Utility restrictions]\label{utilityassumption}
Every \(u\in\{u^*\}\cup\{\hat u_\theta:\theta\in\Theta\}\) satisfies:

\begin{enumerate}
    \item \textbf{Monotonicity.} For every \(m\leq m'\) and \(v\leq v'\),
    \(u(m,v)\leq u(m',v)\) and \(u(m,v)\leq u(m,v')\).

    \item \textbf{Increasing differences.} For every \(m<m'\),
    \[
    u(m',2)-u(m,2)
    \geq
    u(m',1)-u(m,1).
    \]
\end{enumerate}
\end{assumption}

For some results, we impose an additional regularity condition on the subjective model.

\begin{defn}
The subjective model is \textbf{regular} if its parameter can be written as
\(\theta=(k,\gamma)\), with
\[
\Theta=[\underline{k},\overline{k}]\times\Gamma,
\]
where \(0\leq\underline{k}<\overline{k}<\infty\) and \(\Gamma\) is compact, and
there exists a family of utility functions
\(\{g_\gamma:\gamma\in\Gamma\}\) such that
\[
\hat u_{(k,\gamma)}(m,v)
=
k g_\gamma(m,v)
\]
for every \((k,\gamma)\in\Theta\) and \((m,v)\in X\times V\).

A regular subjective model is \textbf{single-template} if \(d=1\). In this case, \(k\) is the only parameter and there exists a fixed utility function \(g\) such that
\begin{equation}\label{eq:single-template}
\hat u_k(m,v)=k g(m,v).
\end{equation}
\end{defn}

\begin{defn}
A regular subjective model is \textbf{scale-rich on \(M\)} if
\(g_\gamma(m,v)>0\) and
\[
\frac{u^*(m,v)}{g_\gamma(m,v)}
\in
[\underline{k},\overline{k}]
\]
for every \(\gamma\in\Gamma\), \(m\in M\setminus\{0\}\), and \(v\in V\).
\end{defn}

Scale richness allows an exact fit in each offered product--type cell
separately. Correct specification on the menu requires a common parameter
that fits all of its cells.

\subsection{Learning and Berk--Nash Equilibrium}

For an offered menu \(M\), a price vector is denoted by
\(\mathbf p=(p_m)_{m\in M}\), where \(p_m\) is the price of product \(m\) and
\(p_0=0\).

Under any utility function \(u\), the payoff of a type-\(v\) consumer who
chooses product \(m\) is \(u(m,v)-p_m\). Given a belief
\(\mu\in\Delta(\Theta)\), the consumer's perceived expected payoff is therefore
\[
\int_\Theta \hat u_\theta(m,v)\,d\mu(\theta)-p_m.
\]

Consumers learn from a common history of market feedback. Each observation
contains the consumer's type, the product chosen, and the resulting satisfaction
measure. Feedback generated by both consumer types is pooled, so all consumers
hold the same belief \(\mu\). They therefore learn not only from observations
generated by consumers of their own type, although they observe satisfaction
only for products that are actually chosen.

Consider a pure consumption profile
\(\mathbf m=(m_1,m_2)\in M^2\), where \(m_v\) is the product chosen by type
\(v\). Under the true data-generating process, satisfaction observations from
type \(v\) follow \(N(u^*(m_v,v),1)\). Under parameter \(\theta\), consumers
instead believe that these observations follow
\(N(\hat u_\theta(m_v,v),1)\).

The weighted Kullback--Leibler divergence associated with \(\mathbf m\) is
\[
K(\theta\mid\mathbf m)
=
\sum_{v\in V}
\lambda_v
D_{\mathrm{KL}}
\left(
N\left(u^*(m_v,v),1\right)
\,\middle\|\,
N\left(\hat u_\theta(m_v,v),1\right)
\right).
\]

The weight \(\lambda_v\) reflects the frequency with which observations from
type \(v\) appear in the market data. Since the objective and subjective satisfaction distributions are Gaussian
with the same unit variance, the weighted Kullback--Leibler divergence can be written as
\[
K(\theta\mid\mathbf m)
=
\frac{1}{2}
\sum_{v\in V}
\lambda_v
\left[
u^*(m_v,v)-\hat u_\theta(m_v,v)
\right]^2.
\]

Thus, in the present environment, finding the parameter that best fits the
observed satisfaction data is equivalent to minimizing a weighted sum of
squared prediction errors.

Let \(\Theta(\mathbf m)\) denote the set of parameters in \(\Theta\) that
minimize \(K(\theta\mid\mathbf m)\). The continuity and compactness assumptions imposed in Section 3.2 ensure that
\(\Theta(\mathbf m)\) is nonempty. This minimization has a Bayesian-learning
interpretation. When consumers repeatedly update their common belief using
Bayes' rule while restricting attention to their potentially misspecified
model, their beliefs become concentrated on the parameters that best fit the
observed market data.

We first focus on pure-strategy Berk--Nash equilibria.

\begin{defn}[Pure-strategy Berk--Nash equilibrium]
Fix an offered set \(M\) and a price vector \(\mathbf p\). A pair
\((\mathbf m,\mu)\), where \(\mathbf m=(m_1,m_2)\in M^2\) and
\(\mu\in\Delta(\Theta)\), is a pure-strategy Berk--Nash equilibrium if:

\begin{enumerate}
    \item \textbf{Subjective optimality.} For every \(v\in V\),
\[
m_v
=
\max\arg\max_{m\in M}
\left\{
\int_\Theta \hat u_\theta(m,v)\,d\mu(\theta)-p_m
\right\}.
\]

Thus, if several products give the consumer the same perceived net payoff, the
consumer chooses the product with the highest quality \(m\).

    \item \textbf{Best fit.} The equilibrium belief assigns probability one to
    the parameters that best fit the data generated by \(\mathbf m\):
    \[
    \operatorname{supp}(\mu)\subseteq\Theta(\mathbf m).
    \]
\end{enumerate}
\end{defn}

\begin{example}
Let \(M=\{0,1,2\}\), with
\(\lambda_1=\lambda_2=1/2\). Suppose that true utility is
\[
u^*(m,v)=\min\{m,v\},
\]

while consumers use the misspecified model
\[
\hat u_\theta(m,v)=\theta mv,
\qquad
\theta\in\Theta=[0,1].
\]

Fix the price vector \(
\mathbf p=(p_1,p_2)=\left(\frac12,2\right).
\)

To illustrate how a BNE is verified, rather than to characterize the complete
set of equilibria, consider the candidate pooling profile
\(\mathbf m=(1,1)\). This means both types of consumers pick the low-quality product. We first calculate the parameter that best fits the data
generated by this profile and then check whether the resulting belief induces
consumers to choose the same profile.

Under this profile, the two observed product--type pairs
are \((m,v) = (1,1)\) and \((1,2)\). True utility equals \(1\) at both pairs, whereas perceived utility equals \(\theta\) and \(2\theta\), respectively.

Since the satisfaction distributions are normal with the same variance, the
WKLD minimization is equivalent to
\[
\min_{\theta\in[0,1]}
\left\{
\frac14(1-\theta)^2
+
\frac14(1-2\theta)^2
\right\}.
\]

The unique best-fitting parameter is
\[
\theta^*=\frac35.
\]

The equilibrium belief is therefore degenerate at \(\theta^*=3/5\). Given this
belief and the fixed prices, the perceived net payoffs of the two types are
\[
\begin{array}{c|ccc}
 & m=0 & m=1 & m=2 \\ \hline
v=1
& 0
& \frac35-\frac12=\frac1{10}
& \frac65-2=-\frac45
\\[8pt]
v=2
& 0
& \frac65-\frac12=\frac7{10}
& \frac{12}{5}-2=\frac25
\end{array}
\]

Both types strictly prefer product \(1\). The consumption profile generated by
the fitted belief is therefore precisely the conjectured profile
\(\mathbf m=(1,1)\). It follows that
\[
\left(
\mathbf m,\mu
\right)
=
\left(
(1,1),\delta_{3/5}
\right)
\]

is a pure-strategy BNE at
\(\mathbf p=(1/2,2)\).

Other candidate profiles can be checked using the same procedure. For example,
under the separating profile \(\mathbf m=(1,2)\), where the low-type consumers pick the low-quality product and the high-type consumers pick the high-quality product, the unique best-fitting
parameter is
\(
\theta^*=\frac{9}{17}.
\)

At this belief, the perceived net payoff of type \(2\) from product \(1\) is
\[
\frac{18}{17}-\frac12=\frac{19}{34},
\]

whereas its perceived net payoff from product \(2\) is
\[
\frac{36}{17}-2=\frac{2}{17}.
\]

Type \(2\) therefore chooses product \(1\), contradicting the candidate profile
\((1,2)\). Hence, \((1,2)\) is not a BNE at the given price vector.

The price vector is treated as fixed in this example, consistently with the
definition of BNE. The monopolist's choice of prices is introduced in the next
subsection.
\end{example}

\subsubsection{Vanishing Experimentation}

An ordinary Berk--Nash equilibrium may be sustained by predictions about
products that are never chosen and therefore generate no feedback. These
predictions may be inherited from consumers' prior beliefs rather than
disciplined by market data. We introduce a vanishing amount of exogenous
experimentation to address this issue.

Let \(\eta=(\eta_1,\eta_2)\) denote the vector of positive type-specific
experimentation rates. For \(|M|>1\), assume \(\eta_v<1/(|M|-1)\) for every
\(v\in V\). Given an intended pure choice \(m_v\in M\), the observed choice
frequency of type \(v\) for each \(m\in M\) is
\[
\sigma_v^\eta(m\mid m_v)
=
\begin{cases}
1-(|M|-1)\eta_v, & \text{if } m=m_v,\\[3pt]
\eta_v, & \text{if } m\neq m_v.
\end{cases}
\]

Thus, every product in \(M\) is chosen with positive probability by every
type. When \(M=\{0\}\), the same formula gives
\(\sigma_v^\eta(0\mid 0)=1\) for both types.

For a pure consumption profile \(\mathbf m=(m_1,m_2)\), define the perturbed
weighted Kullback--Leibler divergence by
\[
K^\eta(\theta\mid\mathbf m)
=
\sum_{v\in V}\lambda_v
\sum_{\tilde m\in M}
\sigma_v^\eta(\tilde m\mid m_v)
D_{\mathrm{KL}}
\left(
N\left(u^*(\tilde m,v),1\right)
\,\middle\|\,
N\left(\hat u_\theta(\tilde m,v),1\right)
\right).
\]

The corresponding set of best-fitting parameters is
\[
\Theta^\eta(\mathbf m)
=
\arg\min_{\theta\in\Theta}
K^\eta(\theta\mid\mathbf m).
\]

\begin{defn}
Fix an offered set \(M\), a price vector \(\mathbf p\), and an experimentation
vector \(\eta=(\eta_1,\eta_2)\) satisfying the bounds above. A pair
\((\mathbf m,\mu^\eta)\), where \(\mathbf m=(m_1,m_2)\in M^2\) and
\(\mu^\eta\in\Delta(\Theta)\), is an \(\eta\)-BNE if the following conditions
hold:

\begin{enumerate}
    \item \textbf{Subjective optimality.} For every \(v\in V\),
    \begin{align}
    m_v
    =
    \max\arg\max_{m\in M}
    \left\{
    \int_\Theta
    \hat u_\theta(m,v)\,d\mu^\eta(\theta)
    -p_m
    \right\}. \label{pbneeq}
    \end{align} 

    \item \textbf{Best fit.} The belief assigns probability one to the
    parameters that best fit the data generated under experimentation:
    \[
    \operatorname{supp}(\mu^\eta)
    \subseteq
    \Theta^\eta(\mathbf m).
    \]
\end{enumerate}
\end{defn}

A sequence \(\{\eta^n\}_{n=1}^{\infty}\), where
\(\eta^n=(\eta_1^n,\eta_2^n)\), is a \textbf{vanishing experimentation path} if
$\eta_v^n\downarrow0$, for every \(v\in V\). For example, experimentation may vanish at the same rate for both types,
\[
\eta^n=(\delta_n,\delta_n),
\qquad
\delta_n\downarrow0,
\]

or at different rates, such as
\[
\eta^n=(\delta_n,\delta_n^2).
\]

In the latter case, experimentation by type \(2\) vanishes faster than
experimentation by type \(1\).

\begin{defn}[Perfect Berk--Nash equilibrium]
Fix an offered set \(M\), a price vector \(\mathbf p\), and a vanishing experimentation path
\(\{\eta^n\}_{n=1}^{\infty}\). A pure-strategy BNE
\((\mathbf m,\mu)\) is a perfect Berk--Nash equilibrium relative to this
path if there exists a sequence of beliefs
\(\{\mu^n\}_{n=1}^{\infty}\) such that, for all sufficiently large \(n\),
\((\mathbf m,\mu^n)\) is an \(\eta^n\)-BNE and
\[
\mu^n\Rightarrow\mu.
\]
\end{defn}

The refinement is particularly important for the no-trade profile
\(\mathbf m=(0,0)\). Since no positive product is purchased, consumers learn
nothing about \(\theta\) from market feedback, and no trade may be sustained
entirely by their prior beliefs. Vanishing experimentation ensures that every
product is occasionally purchased, allowing consumers to learn from the
resulting satisfaction data.

A similar, but less extreme, issue can arise under a pooling profile
\(\mathbf m=(\bar m,\bar m)\). Consumers learn from the satisfaction generated
by the product that both types purchase, but not from the products that remain
unchosen. If several parameters fit the observed satisfaction equally well
while making different predictions about the unchosen products, vanishing
experimentation generates the additional data needed to distinguish between
them.

Experimentation need not vanish at the same rate across consumer types. For example, one type may experiment at rate \(\delta_n\) while the other experiments at rate \(\delta_n^2\). When the on-path data do not uniquely identify \(\theta\), the limiting belief may depend on these relative rates. We therefore define pBNE relative to a specified vanishing experimentation path.

The preceding discussion shows that relative experimentation rates can affect which parameter is selected when the equilibrium observations do not uniquely identify \(\theta\). There is, however, an important case in which the relative rates do not matter. If the subjective family contains the true utility function, every positive experimentation vector generates observations from all product--type pairs, and a correctly specified parameter achieves zero prediction error at every pair. The following lemma formalises this observation.

\begin{lemma}[Correct specification under full-support experimentation]
\label{correctspecificationlemma}
Define
\[
\Theta^*
=
\left\{
\theta\in\Theta:
\hat u_\theta(m,v)=u^*(m,v)
\text{ for every }(m,v)\in M\times V
\right\}.
\]
Suppose that \(\Theta^*\neq\varnothing\). Then, for every consumption profile
\(\mathbf m\) and every experimentation vector admissible for \(M\),
\[
\Theta^\eta(\mathbf m)=\Theta^*.
\]
Consequently, every pBNE belief is supported on parameters that correctly
predict utility throughout \(M\times V\), independently of the consumption
profile and the relative rates at which experimentation vanishes. If
\(\Theta^*=\{\theta^*\}\), then every pBNE belief is degenerate at
\(\theta^*\).
\end{lemma}

\begin{proof}
Every parameter in \(\Theta^*\) predicts all observed utilities correctly and
therefore achieves zero loss. Any parameter outside \(\Theta^*\) makes an
incorrect prediction for at least one product--type pair; because full-support
experimentation gives that pair positive weight, its loss is strictly positive.
Hence, \(\Theta^\eta(\mathbf m)=\Theta^*\), and the conclusions for pBNE
beliefs follow immediately.
\end{proof}

\begin{example}[Full-support experimentation selects the truth]

Let \(M=\{0,1,2\}\) and \(V=\{1,2\}\), and suppose
\[
u^*(m,v)
=
\begin{cases}
0, & m=0,\\
m+v, & m>0,
\end{cases}
\]
while consumers use the two-parameter model
\[
\hat u_{k,b}(m,v)
=
\begin{cases}
0, & m=0,\\
k(m+bv), & m>0,
\end{cases}
\]
where \(\Theta\) is compact and contains both \((k,b) = (1,1)\) and
\((1/2,3)\).

Consider the profile \(\mathbf m=(1,2)\). Without experimentation,
equilibrium feedback is fitted perfectly by every parameter satisfying
\[
k(1+b)=2.
\]
For example, both \((k,b)=(1,1)\) and \((k,b)=(1/2,3)\) produce zero
on-path prediction error.

Full-support experimentation distinguishes between these parameters. In
particular,
\[
\hat u_{\frac12,3}(2,1)=\frac52\neq3=u^*(2,1),
\qquad
\hat u_{\frac12,3}(1,2)=\frac72\neq3=u^*(1,2).
\]
By contrast, \((k,b)=(1,1)\) correctly predicts utility at every
product--type pair. Indeed, matching utility at both \((1,1)\) and
\((2,1)\) requires
\[
k(1+b)=2
\qquad\text{and}\qquad
k(2+b)=3,
\]
which uniquely gives \(k=b=1\). Hence, whenever
\(\eta_v>0\) for every \(v\in V\), the perturbed fitting problem uniquely
selects \((k,b)=(1,1)\), even when the weights placed on experimental
observations are arbitrarily small.
\end{example}

\subsection{The Monopolist's Problem}

Fix an exogenous vanishing experimentation path \(\{\eta^n\}_{n=1}^{\infty}\),
known to the monopolist before it chooses the offered set and prices. The
monopolist evaluates every candidate choice along this same path.

The monopolist chooses which products to offer, \(M\subseteq X\) with
\(0\in M\), and a price vector \(\mathbf p\in\mathbb R^M\) for the offered
products, maintaining the normalization \(p_0=0\). The monopolist knows the
market primitives and the consumers' subjective model, but does not observe
the type of any individual consumer. Production costs are normalized to zero.

Given a price vector \(\mathbf p\) and a consumption profile
\(\mathbf m=(m_1,m_2)\), the monopolist's profit is
\[
\pi(\mathbf p,\mathbf m)
=
\lambda_1p_{m_1}+\lambda_2p_{m_2}.
\]

For each offered set \(M\) and price vector \(\mathbf p\), let
\(\mathcal E^{\mathrm{pBNE}}(M,\mathbf p)\subseteq M^2\) denote the set of
consumption profiles that arise in some pBNE for that choice relative to the
fixed path. The monopolist considers only choices for which this set is
nonempty and evaluates each according to the least profitable pBNE that it
may generate. Its robust pricing problem is therefore
\[
\Pi^{\mathrm{pBNE}}
=
\sup_{\substack{M\subseteq X,\;0\in M\\
\mathbf p\in\mathbb R^M,\;p_0=0\\
\mathcal E^{\mathrm{pBNE}}(M,\mathbf p)\ne\varnothing}}
\min_{\mathbf m\in\mathcal E^{\mathrm{pBNE}}(M,\mathbf p)}
\pi(\mathbf p,\mathbf m).
\]

This follows the max--min convention commonly used in mechanism design when a
mechanism may induce multiple equilibria. The inner minimum exists because the
set of pBNE profiles at each admissible choice is finite and nonempty. The
outer supremum allows the best robust profit to be approached by a sequence
of admissible prices for a given offered set. The monopolist can guarantee
zero profit by choosing \(M=\{0\}\), for which \((0,0)\) is the unique pBNE
consumption profile.

To evaluate the inner minimum, we must determine which consumption profiles can
be supported as pBNE for a given offered set and price vector. In particular,
consumers must be willing to make the choices specified by a candidate profile
under a limiting best-fitting belief. These choices can be characterized using the consumers'
individual-rationality and incentive-compatibility constraints. To state these
constraints, define perceived expected utility under belief \(\mu\)
by
\[
\bar u_\mu(m,v)
=
\int_\Theta \hat u_\theta(m,v)\,d\mu(\theta).
\]

For a consumption profile \(\mathbf m=(m_1,m_2)\) to be subjectively optimal
under \((\mathbf p,\mu)\), the individual-rationality constraint for each type
\(v\in V\) is
\[
\bar u_\mu(m_v,v)-p_{m_v}\geq 0.
\tag{\(\mathrm{IR}_v\)}
\]

The corresponding incentive-compatibility constraints are
\[
\bar u_\mu(m_v,v)-p_{m_v}
\geq
\bar u_\mu(m,v)-p_m
\qquad
\text{for every }m\in M\setminus\{0,m_v\}.
\tag{\(\mathrm{IC}_{v,m}\)}
\]

In particular, under a separating profile with \(m_1<m_2\), the incentive
constraints between the two assigned products imply
\[
\bar u_\mu(m_2,1)-\bar u_\mu(m_1,1)
\leq
p_{m_2}-p_{m_1}
\leq
\bar u_\mu(m_2,2)-\bar u_\mu(m_1,2).
\]

A consumption profile \(\mathbf m\) belongs to
\(\mathcal E^{\mathrm{pBNE}}(M,\mathbf p)\) only if there exists a belief \(\mu\) such that the incentive and individual-rationality constraints hold and \(\mu\) is a limiting best-fitting belief under vanishing experimentation. Market feedback may fail to identify the parameter of the subjective model \textbf{uniquely}. In particular, several parameters may fit the observed satisfaction data equally well while making different predictions about products that are not chosen in equilibrium. Because the incentive constraints depend on these counterfactual predictions, different best-fitting beliefs may support different consumption profiles for the same offered set and price vector. This weak-identification problem is one source of pBNE multiplicity and motivates the minimum in the monopolist's robust objective.

\subsection{Equilibrium Analysis}

\begin{remark}[Price ordering]
When both positive products are offered, it is without loss to restrict
attention to price vectors satisfying \(p_2\geq p_1\). If \(p_1>p_2\),
product \(2\) provides weakly higher perceived utility at a lower price.
Lowering \(p_1\) to \(p_2\) preserves every type's intended choice at every
belief because ties favour product \(2\). The two price vectors therefore
give the same pBNE profiles and profits.
\end{remark}

The preceding remark restricts the ordering of prices. We next derive a separate restriction on equilibrium consumption. Since both types hold the same belief and perceived expected utility has increasing differences, product choice must be weakly increasing in consumer type.

\begin{lemma}[Monotonicity of pBNE profiles]
Every pBNE consumption profile
\(\mathbf m=(m_1,m_2)\) is weakly increasing:
\[
m_1\leq m_2.
\]

\end{lemma}

\begin{proof}
Both consumer types hold the same belief \(\mu\). Therefore,
\(\bar u_\mu\) inherits increasing differences from the perceived utility
functions.

Suppose instead that \(m_1>m_2\). Since type \(1\) chooses \(m_1\), subjective
optimality implies
\[
p_{m_1}-p_{m_2}
\leq
\bar u_\mu(m_1,1)-\bar u_\mu(m_2,1).
\]

Since type \(2\) chooses the lower product \(m_2\), the inequality must be
strict; otherwise, the \(\max\arg\max\) rule would select \(m_1\). Hence,
\[
p_{m_1}-p_{m_2}
>
\bar u_\mu(m_1,2)-\bar u_\mu(m_2,2).
\]

These inequalities contradict increasing differences, which requires
\[
\bar u_\mu(m_1,2)-\bar u_\mu(m_2,2)
\geq
\bar u_\mu(m_1,1)-\bar u_\mu(m_2,1).
\]

Therefore, \(m_1\leq m_2\).
\end{proof}

Across the offered sets \(M\subseteq X\), monotonicity restricts the possible
pBNE consumption profiles to
\[
(0,0),\quad
(0,1),\quad
(0,2),\quad
(1,1),\quad
(1,2),\quad
(2,2).
\]
For a given offered set, only profiles in \(M^2\) are feasible.

\newpage
\section{The Profit Effects of Misspecification}

Section 3 characterized the consumption profiles that may arise in pBNE. We
now examine whether misspecification raises or lowers the monopolist's robust
profit relative to the correctly specified benchmark.

Let \(\Pi^*\) denote the monopolist's optimal profit under correct specification. We ask whether robust profit under misspecification, \(\Pi^{\mathrm{pBNE}}\), can exceed \(\Pi^*\).

In the examples below, both types experiment at the same rate at each perturbation unless stated otherwise.

The next result considers a regular subjective model whose parameter bounds are sufficiently wide. When only one consumer type purchases one product, the market generates only one informative on-path observation cell. A sufficiently large upper bound on \(k\) ensures that the consumers' fitting problem can select a scale that matches true utility at this cell exactly. 

\begin{lemma}[High-type-only profiles]
\label{hightypeonlylemma}
Suppose the subjective model is scale-rich on the offered menu \(M\).
For \(m\in M\setminus\{0\}\), a pBNE
with consumption profile \((0,m)\) cannot generate profit strictly greater
than \(\Pi^*\).
\end{lemma}

\begin{proof}
Under \((0,m)\), the only informative on-path observation is the high type's
utility from product \(m\). Scale richness allows this observation to be
fitted exactly, so every limiting best-fitting belief satisfies
\[
\bar u_\mu(m,2)=u^*(m,2).
\]
The high type's participation constraint therefore implies
\[
p_m\leq u^*(m,2),
\]
and hence
\[
\pi(\mathbf p,(0,m))
=
\lambda_2p_m
\leq
\lambda_2u^*(m,2).
\]
Under correct specification, the monopolist can obtain at least this profit by
selling product \(m\) at price \(u^*(m,2)\). Therefore,
\[
\pi(\mathbf p,(0,m))
\leq
\Pi^*.
\]
\end{proof}

Both high-type-only profiles can matter when determining the monopolist's
optimal robust profit under misspecification. The next lemma gives conditions
under which selling only product \(2\) guarantees at least as much profit as
any equilibrium with profile \((0,1)\).

\begin{lemma}[When \((0,1)\) is dominated]
\label{lowproducthighonlylemma}
Suppose the subjective model is scale-rich on both \(\{0,1\}\) and
\(\{0,2\}\), and at least one of the following conditions holds.
\begin{enumerate}[label=(\roman*)]
    \item Some \(\theta\in\Theta\) satisfies
    \(\hat u_\theta(2,v)=u^*(2,v)\) for both types.
    \item The subjective model is single-template, with \(g\) as in
    \eqref{eq:single-template}, and
    \[
    \frac{u^*(2,1)}{g(2,1)}\geq\frac{u^*(2,2)}{g(2,2)}.
    \]
\end{enumerate}
Offering \(M=\{0,2\}\) at \(p_2=u^*(2,2)\) guarantees profit of at least
\(\lambda_2u^*(2,2)\). This is weakly greater than the profit of any pBNE with
profile \((0,1)\), and strictly greater if \(u^*(2,2)>u^*(1,2)\).
\end{lemma}

\begin{proof}
Under \((0,1)\), scale richness allows the high type's utility from product
\(1\) to be fitted exactly. The high type's participation constraint therefore
bounds profit by \(\lambda_2u^*(1,2)\).

To guarantee the revenue from \((0,2)\), offer \(M=\{0,2\}\) at
\(p_2=u^*(2,2)\). Only no trade could give less. Under (ii), every perturbed
fit is a weighted average of the two ratios, so the scale is at least the
right-hand ratio. The high type therefore buys at \(p_2\) even under the
no-trade fit. With strict inequality, the scale is below the left-hand
ratio, so the low type stays out. Under \((0,2)\), the scale converges to
the right-hand ratio and the high type still buys at a tie. Under (i),
including equality in (ii), experimentation fits both values exactly, so
the high type buys at a tie for every perturbation and in the limit.

The menu thus guarantees at least \(\lambda_2u^*(2,2)\geq\lambda_2u^*(1,2)\).
\end{proof}

When Lemma~\ref{lowproducthighonlylemma} applies, menus whose worst-case
profile is \((0,1)\) can be matched or outperformed by selling only product
\(2\). In the general model, \((0,1)\) remains a candidate for the optimal
robust profit.

No trade yields zero. On a scale-rich menu, Lemma~\ref{hightypeonlylemma}
bounds the profit of either high-type-only profile by \(\Pi^*\). Thus a
scale-rich menu whose robust profit exceeds \(\Pi^*\) must have all of its
pBNE profiles among
\[
(1,1),\qquad
(1,2),\qquad
(2,2).
\]
The worst-case calculation for a given menu includes every coexisting pBNE,
including \((0,0)\), \((0,1)\), and \((0,2)\) whenever they are supported.

\subsection{Example 1: Log-Linear Misspecification Model}\label{linmis}

Consider \( M=\{0,1,2\}\) and \( V=\{1,2\}\) and let \(\lambda := \lambda_1\).
Set the true utility to
\[
  \trueu(m,v)=\min\{m,v\},
\]
so low‑type consumers \((v=1)\) obtain no extra benefit from a higher‑quality product, whereas high‑type consumers \((v=2)\) value quality linearly. This models the case of casual versus committed gamers choosing laptops.
\medskip

\medskip
\noindent
\textbf{Correctly specified benchmark.}  
If consumers’ perceived utility equals \(\trueu\), three equilibrium candidates are possible.  
For each \(\mathbf m\in\{(2,2),(1,2),(0,2)\}\) the monopolist’s profit‑maximising prices and the resulting profits (per consumer) are

\begin{enumerate}[label=(\arabic*)]
  \item \(\mathbf p_{(2,2)}=(1,1)\), profit \(=1\);
  \item \(\mathbf p_{(1,2)}=(1,2)\), profit \(=2-\lambda\);
  \item \(\mathbf p_{(0,2)}=(\infty,2)\), profit \(=2-2\lambda\).
\end{enumerate}

Because \(2-\lambda>\max\{1,2-2\lambda\}\) for every \(\lambda\in(0,1)\), the monopolist induces \(\mathbf m=(1,2)\), earning \(2-\lambda\) per consumer.

\medskip
\noindent
\textbf{Misspecified model.}
Consumers believe that utility belongs to the log-linear family
\[
\left\{
\hat u_\theta(m,v)=\theta mv:
\theta\in\Theta
\right\},
\]
where
\[
\Theta=[0,\overline{\theta}]
\]
and \(\overline{\theta}\geq1\). This is a regular single-template subjective
model, with \(\theta\) as its scale parameter and \(g(m,v)=mv\).

After choosing \(m_v\), the consumer observes
\[
y_{m_v,v}
=
u^*(m_v,v)+\varepsilon
=
\min\{m_v,v\}+\varepsilon.
\]

\paragraph{Weighted KL minimisation.}
Since the subjective model has only one parameter, the limiting wKLD
objective is a quadratic in \(\theta\). For every nonzero consumption profile
\(\mathbf m=(m_1,m_2)\neq(0,0)\), the best-fitting parameter is uniquely
determined by
\[
\theta^*(\mathbf m,\lambda)
=
\arg\min_{\theta\in\Theta}
\left\{
\lambda
\bigl(\theta m_1-\min\{m_1,1\}\bigr)^2
+
(1-\lambda)
\bigl(2\theta m_2-\min\{m_2,2\}\bigr)^2
\right\}.
\]

\paragraph{First-order condition.}
The first-order condition gives
\begin{equation}\label{linmisfoc}
\theta^*(\mathbf m,\lambda)
=
\frac{
2m_2^2(1-\lambda)+m_1\lambda
}{
4m_2^2(1-\lambda)+m_1^2\lambda
}.
\end{equation}
Thus, the limiting belief is degenerate at
\(\theta^*(\mathbf m,\lambda)\), and perceived utility is
\[
\bar u_\mu(m,v)
=
\theta^*(\mathbf m,\lambda)mv.
\]
In particular, when \(m_1=0\) and \(m_2>0\),
\[
\theta^*(\mathbf m,\lambda)=\frac12.
\]

For the no-trade profile \((0,0)\), the limiting on-path objective is constant in \(\theta\), so the parameter is not identified by the expression above.

\paragraph{Solution approach (profile-by-profile).}
Characterising pBNE outcomes directly is cumbersome because a given price
vector \(\mathbf p\) may support several consumption profiles. I therefore
proceed indirectly. For each candidate profile \(\mathbf m\), I first use
\eqref{linmisfoc} to calculate its fitted parameter
\[
\theta^*_{\mathbf m}
:=
\theta^*(\mathbf m,\lambda).
\]
I then derive the incentive and individual-rationality conditions under which
\(\mathbf m\) can be supported as a pBNE.

For each of the four profiles that may generate an  optimal robust profit in the misspecified environment, I first calculate the revenue-maximising supporting prices. I then check whether any other pBNE profile coexists at those prices. Importantly, a coexisting profile generally generates different market observations and therefore a different fitted parameter. Thus, when testing whether \(\mathbf m'\) coexists at prices designed for \(\mathbf m\), its incentive conditions must be evaluated at \(\theta^*_{\mathbf m'}\), rather than at \(\theta^*_{\mathbf m}\).

For later reference, \eqref{linmisfoc} gives
\[
\theta^*_{(2,2)}
=
\theta^*_{(0,2)}
=
\theta^*_{(0,1)}
=
\frac12,
\]
whereas
\[
\theta^*_{(1,2)}
=
\frac{8-7\lambda}{16-15\lambda}
\qquad\text{and}\qquad
\theta^*_{(1,1)}
=
\frac{2-\lambda}{4-3\lambda}.
\]
For every \(\lambda\in(0,1)\), these fitted parameters satisfy
\[
\frac12
<
\theta^*_{(1,2)}
<
\theta^*_{(1,1)}
<
1.
\]
In particular,
\[
\theta^*_{(1,1)}-\theta^*_{(1,2)}
=
\frac{6\lambda(1-\lambda)}
{(4-3\lambda)(16-15\lambda)}
>
0.
\]

\medskip
\noindent
\textbf{(1) \(\mathbf m=(2,2)\).}

The pBNE fit is
\[
\theta^*_{(2,2)}=\frac12.
\]
Since the low type has the tighter constraints, it is sufficient to require
\begin{align}
\mathrm{IR}_{L}^{(2,2)}:\qquad
p_2
&\leq
\hat u_{\theta^*_{(2,2)}}(2,1)
=
2\theta^*_{(2,2)}
=
1,
\label{eq:22-irl}
\\
\mathrm{IC}_{L}^{(2,2)}:\qquad
p_2-p_1
&\leq
\hat u_{\theta^*_{(2,2)}}(2,1)
-
\hat u_{\theta^*_{(2,2)}}(1,1)
=
\theta^*_{(2,2)}
=
\frac12.
\label{eq:22-icl}
\end{align}
The second inequality is weak because, under the \(\max\arg\max\) rule, a
low-type consumer who is indifferent between products \(1\) and \(2\) chooses
product \(2\).

Revenue is maximised by setting \(p_2=1\). Since product \(1\) is not purchased,
its price does not directly affect revenue. Any \(p_1\geq1/2\) supports the profile; below, we select \(p_1=1/2\) to eliminate coexisting profiles.

\medskip
\noindent
\textbf{(2) \(\mathbf m=(1,2)\).}

The pBNE fit is
\[
\theta^*_{(1,2)}
=
\frac{8-7\lambda}{16-15\lambda}.
\]
For the low type to purchase product \(1\), individual rationality requires
\begin{equation}
\mathrm{IR}_{L}^{(1,2)}:\qquad
p_1
\leq
\hat u_{\theta^*_{(1,2)}}(1,1)
=
\theta^*_{(1,2)}.
\label{eq:12-irl}
\end{equation}
The low type must strictly prefer product \(1\) to product \(2\), while the
high type may be indifferent because the tie-breaking rule selects product
\(2\). Hence,
\begin{align}
\mathrm{IC}_{L}^{(1,2)}:\qquad
p_2-p_1
&>
\hat u_{\theta^*_{(1,2)}}(2,1)
-
\hat u_{\theta^*_{(1,2)}}(1,1)
=
\theta^*_{(1,2)},
\label{eq:12-icl}
\\
\mathrm{IC}_{H}^{(1,2)}:\qquad
p_2-p_1
&\leq
\hat u_{\theta^*_{(1,2)}}(2,2)
-
\hat u_{\theta^*_{(1,2)}}(1,2)
=
2\theta^*_{(1,2)}.
\label{eq:12-ich}
\end{align}
The high type's individual-rationality constraint is implied by
\eqref{eq:12-irl} and \eqref{eq:12-ich}.

The limiting revenue-maximising prices bind
\eqref{eq:12-irl} and \eqref{eq:12-ich}:
\[
\mathbf p_{(1,2)}
=
\left(
\theta^*_{(1,2)},
3\theta^*_{(1,2)}
\right)
=
\left(
\frac{8-7\lambda}{16-15\lambda},
\frac{24-21\lambda}{16-15\lambda}
\right).
\]

\medskip
\noindent
\textbf{(3) \(\mathbf m=(0,2)\).}

The pBNE fit is
\[
\theta^*_{(0,2)}=\frac12.
\]
For the low type to choose the outside option, both positive products must give strictly negative perceived net utility:
\begin{align}
\mathrm{IC}_{L,1}^{(0,2)}:\qquad
p_1
&>
\hat u_{\theta^*_{(0,2)}}(1,1)
=
\frac12,
\label{eq:02-icl1}
\\
\mathrm{IC}_{L,2}^{(0,2)}:\qquad
p_2
&>
\hat u_{\theta^*_{(0,2)}}(2,1)
=
1.
\label{eq:02-icl2}
\end{align}
For the high type to purchase product \(2\), its incentive and
individual-rationality constraints are
\begin{align}
\mathrm{IC}_{H}^{(0,2)}:\qquad
p_2-p_1
&\leq
\hat u_{\theta^*_{(0,2)}}(2,2)
-
\hat u_{\theta^*_{(0,2)}}(1,2)
=
1,
\label{eq:02-ich}
\\
\mathrm{IR}_{H}^{(0,2)}:\qquad
p_2
&\leq
\hat u_{\theta^*_{(0,2)}}(2,2)
=
2.
\label{eq:02-irh}
\end{align}

Revenue is maximised by setting \(p_2=2\). At this price,
\eqref{eq:02-ich} requires \(p_1\geq1\). Hence, any
\(p_1\in[1,2]\) supports the profile. Below, we select
\[
\mathbf p_{(0,2)}=(2,2)
\]
to eliminate coexisting profiles. Conditional on \((0,2)\) being selected,
the resulting profit is
\[
2(1-\lambda).
\]

\medskip
\noindent
\textbf{(4) \(\mathbf m=(1,1)\).}

The pBNE fit is
\[
\theta^*_{(1,1)}
=
\frac{2-\lambda}{4-3\lambda}.
\]
Pooling on product \(1\) requires the low type to participate and the high
type to prefer product \(1\) to product \(2\):
\begin{align}
\mathrm{IR}_{L}^{(1,1)}:\qquad
p_1
&\leq
\hat u_{\theta^*_{(1,1)}}(1,1)
=
\theta^*_{(1,1)},
\label{eq:11-irl}
\\
\mathrm{IC}_{H}^{(1,1)}:\qquad
p_2-p_1
&>
\hat u_{\theta^*_{(1,1)}}(2,2)
-
\hat u_{\theta^*_{(1,1)}}(1,2)
=
2\theta^*_{(1,1)}.
\label{eq:11-ich}
\end{align}
The remaining low-type IC constraint and high-type IR constraint are implied
by \eqref{eq:11-irl} and \eqref{eq:11-ich}.

Revenue is maximised by setting
\[
p_1=\theta^*_{(1,1)}
=
\frac{2-\lambda}{4-3\lambda}
\]
and choosing any
\[
p_2>3\theta^*_{(1,1)}
=
\frac{6-3\lambda}{4-3\lambda}.
\]

\medskip
\noindent
\textbf{(5) \(\mathbf m=(0,1)\).}

The pBNE fit is
\[
\theta^*_{(0,1)}=\frac12.
\]
For the low type to choose the outside option rather than product \(1\),
\begin{equation}
\mathrm{IC}_{L}^{(0,1)}:\qquad
p_1
>
\hat u_{\theta^*_{(0,1)}}(1,1)
=
\frac12.
\label{eq:01-icl}
\end{equation}
For the high type to purchase product \(1\), it must prefer product \(1\) to
product \(2\) and weakly prefer it to the outside option:
\begin{align}
\mathrm{IC}_{H}^{(0,1)}:\qquad
p_2-p_1
&>
\hat u_{\theta^*_{(0,1)}}(2,2)
-
\hat u_{\theta^*_{(0,1)}}(1,2)
=
1,
\label{eq:01-ich}
\\
\mathrm{IR}_{H}^{(0,1)}:\qquad
p_1
&\leq
\hat u_{\theta^*_{(0,1)}}(1,2)
=
1.
\label{eq:01-irh}
\end{align}
These conditions also imply that the low type prefers the outside option to
product \(2\).

\paragraph{Coexisting profiles at \(\mathbf p_{(2,2)}\).}
Among the revenue-maximising prices supporting \((2,2)\), choose
\[
\mathbf p_{(2,2)}
=
\left(\frac12,1\right).
\]
At these prices, \((2,2)\) satisfies \eqref{eq:22-irl} and
\eqref{eq:22-icl} with equality at the limiting fit. Experimental purchases
of product \(1\) by low types raise the fitted scale above \(1/2\), so both
constraints hold at positive perturbations as well.

Consider the other candidate profiles, each evaluated using its own fitted
parameter. Under \((1,2)\), the fit changes to
\(\theta^*_{(1,2)}>1/2\), so its low-type IC constraint
\eqref{eq:12-icl} would require
\[
p_2-p_1>\theta^*_{(1,2)},
\]
which is not the case here as $1 - \tfrac12 = \tfrac12$. Under \((0,2)\), the fit returns to \(1/2\), but
\eqref{eq:02-icl1} requires \(p_1>1/2\), which fails. Under \((1,1)\),
the fit becomes \(\theta^*_{(1,1)}>1/2\), and
\eqref{eq:11-ich} would require
\[
p_2 - p_1 > 2\theta^*_{(1,1)},
\]
which also fails as $1 - \tfrac12 = \tfrac12$. Finally, \((0,1)\) is excluded by \eqref{eq:01-icl}, since \(p_1=1/2\).

Thus, no other nonzero profile coexists at \(\mathbf p_{(2,2)}\), and the
robust profit generated through \((2,2)\) is
\[
\Pi_{(2,2)}^{\mathrm{pBNE}}=1.
\]

\paragraph{Coexistence near the limiting prices for separation.}
Consider the limiting revenue-maximising prices
\[
\mathbf p_{(1,2)}
=
\left(
\theta^*_{(1,2)},
3\theta^*_{(1,2)}
\right),
\]

If the profile were \((2,2)\), the fitted parameter would change to
\(\theta^*_{(2,2)}=1/2\). Its low-type IR constraint
\eqref{eq:22-irl} would then require \(p_2\leq1\), whereas
\(p_2=3\theta^*_{(1,2)}>1\). Hence, \((2,2)\) cannot coexist.

If the profile were \((0,2)\), the fitted parameter would again be \(1/2\).
Its high-type IC constraint \eqref{eq:02-ich} would require
\[
p_2-p_1\leq1.
\]
However,
\[
p_2-p_1
=
2\theta^*_{(1,2)}
>
1,
\]
so \((0,2)\) cannot coexist.

If the profile were \((1,1)\), the fitted parameter would instead be
\(\theta^*_{(1,1)}\). By \eqref{eq:11-ich}, this profile requires
\[
p_2-p_1>2\theta^*_{(1,1)}.
\]
Since
\[
\theta^*_{(1,2)}
<
\theta^*_{(1,1)},
\]
the actual markup \(2\theta^*_{(1,2)}\) is too small, so \((1,1)\)
cannot coexist.

By contrast, under \((0,1)\) the fitted parameter becomes
\(\theta^*_{(0,1)}=1/2\). Since
\[
\frac12
<
\theta^*_{(1,2)}
<
1
\qquad\text{and}\qquad
2\theta^*_{(1,2)}>1,
\]
conditions \eqref{eq:01-icl}, \eqref{eq:01-ich}, and
\eqref{eq:01-irh} all hold with slack. Profile \((0,1)\) therefore survives at
these prices and at nearby prices.

To eliminate profile \((0,1)\), set \(p_1=1/2\) and choose a markup just
below \(2\theta^*_{(1,2)}\), keeping it above \(1\). The limiting prices are
\[
\widetilde{\mathbf p}_{(1,2)}
=
\left(
\frac12,
\frac12+2\theta^*_{(1,2)}
\right).
\]
The displayed markup binds the high type's incentive constraint at the
limit. With equal experimentation, the low type's purchase of product \(1\)
receives less weight relative to the other purchases. This lowers the fitted
scale, so the constraint fails at positive perturbations. At the nearby prices,
\eqref{eq:12-irl}--\eqref{eq:12-ich} hold with slack at the limit and
continue to hold for sufficiently small perturbations. Profile \((0,1)\)
is excluded by \(p_1=1/2\), and the markup above \(1\) rules out \((0,2)\)
and \((2,2)\). The markup is also below \(2\theta^*_{(1,1)}\), which rules
out \((1,1)\).

The supremum of robust profit under separation is therefore
\[
\begin{aligned}
\Pi_{(1,2)}^{\mathrm{pBNE}}
&=
\lambda\left(\frac12\right)
+
(1-\lambda)
\left(
\frac12+2\theta^*_{(1,2)}
\right)
\\
&=
\frac12
+
(1-\lambda)
\frac{16-14\lambda}{16-15\lambda}.
\end{aligned}
\]

\paragraph{Coexisting profiles at \(\mathbf p_{(0,2)}\).}
Consider
\[
\mathbf p_{(0,2)}=(2,2).
\]

Under \((2,2)\), the low-type individual-rationality constraint
\eqref{eq:22-irl} requires \(p_2\leq1\), which fails.

Profiles \((1,2)\) and \((1,1)\) cannot coexist because their low-type
individual-rationality constraints require, respectively,
\[
p_1\leq\theta^*_{(1,2)}<1
\]
and
\[
p_1\leq\theta^*_{(1,1)}<1,
\]
whereas \(p_1=2\). Profile \((0,1)\) is also excluded because
\eqref{eq:01-irh} requires \(p_1\leq1\).

Under profiles \((0,0)\) and \((0,2)\), experimentation raises the scale
above \(1/2\), so the high type buys product \(2\) at price \(2\).
The low type stays out for sufficiently small perturbations under
\((0,2)\), so this is the unique pBNE at \(\mathbf p_{(0,2)}=(2,2)\).
Its robust profit is
\[
\Pi_{(0,2)}^{\mathrm{pBNE}}
=
2(1-\lambda).
\]

\paragraph{Coexistence under low-quality pooling.}
The limiting price for \((1,1)\) is
\[
p_1=\theta^*_{(1,1)}
=
\frac{2-\lambda}{4-3\lambda}
\]
when \(p_2\) is sufficiently high that no profile involving product \(2\)
can be supported.

Although the target profile has fitted parameter
\(\theta^*_{(1,1)}\), the candidate profile \((0,1)\) would generate
\(\theta^*_{(0,1)}=1/2\). Since
\[
\frac12
<
\theta^*_{(1,1)}
<
1,
\]
profile \((0,1)\) survives at that price and at nearby prices with a
sufficiently large markup.

To eliminate \((0,1)\), lower \(p_1\) to \(1/2\) while keeping \(p_2\)
sufficiently high. The profile \((1,1)\) remains supported because
\(1/2<\theta^*_{(1,1)}\), whereas \((0,1)\) is excluded by
\eqref{eq:01-icl}. The robust profit generated through \((1,1)\) is therefore
\[
\Pi_{(1,1)}^{\mathrm{pBNE}}
=
\frac12.
\]

At all the prices above with \(p_1=1/2\), profile \((0,0)\) is excluded.
The no-trade fit is at least \(1/2\), so the high type's perceived value of
product \(1\) is at least \(1\).

\medskip

\noindent
\textbf{Comparative Profits.}

The profile-by-profile analysis gives
\[
\begin{aligned}
\Pi^*
&=
2-\lambda,
\\
\Pi_{(2,2)}^{\mathrm{pBNE}}
&=
1,
\\
\Pi_{(1,2)}^{\mathrm{pBNE}}
&=
\frac12
+
(1-\lambda)
\frac{16-14\lambda}{16-15\lambda},
\\
\Pi_{(1,1)}^{\mathrm{pBNE}}
&=
\frac12,
\\
\Pi_{(0,2)}^{\mathrm{pBNE}}
&=
2(1-\lambda).
\end{aligned}
\]

For the high-type-only profile \((0,2)\), the fitted parameter is
\(\theta^*_{(0,2)}=1/2\), so consumers correctly perceive the high type's
utility from product \(2\):
\[
\hat u_{\theta^*_{(0,2)}}(2,2)
=
u^*(2,2)
=
2.
\]
The profit \(2(1-\lambda)\) is guaranteed by offering \(M=\{0,2\}\) at
\(p_2=2\). The model with \(\theta=1/2\) also fits the low type's utility from
product \(2\) exactly, so Lemma~\ref{lowproducthighonlylemma} applies. The
profile \((0,1)\) earns at most \(1-\lambda\), strictly below this guarantee.
For some values of \(\lambda\), \((0,2)\) can still maximize robust profit
under misspecification.

Under separation with \(p_1>1/2\), the markup exceeds \(\theta^*_{(1,2)}>1/2\)
and \(p_1<1\). Profile \((0,1)\) then coexists if the markup exceeds \(1\),
and profile \((0,2)\) coexists otherwise. At a markup of exactly \(1\),
experimentation raises the fitted scale under \((0,2)\) above \(1/2\), so
the high type still chooses product \(2\). Under low-quality pooling with
\(p_1>1/2\), profile \((0,1)\) coexists because either product \(2\) is absent
or the markup required for pooling exceeds \(1\). These menus therefore
guarantee at most \(2(1-\lambda)\).

It follows that the monopolist's optimal robust profit under misspecification
is
\begin{equation}\label{eq:loglinear-robust-profit}
\Pi^{\mathrm{pBNE}}
=
\max
\left\{
1,\,
2(1-\lambda),\,
\frac12
+
(1-\lambda)
\frac{16-14\lambda}{16-15\lambda}
\right\}.
\end{equation}

\begin{figure}[ht]
\centering
\begin{tikzpicture}[scale=1.0]
\begin{axis}[
    width=12cm,
    height=8cm,
    xlabel={\(\lambda\)},
    ylabel={Profit},
]

\addplot[
    black,
    thin,
    solid,
    domain=0:1
]
{1};

\addplot[
    black,
    thin,
    dashed,
    domain=0:1
]
{0.5+(1-x)*(16-14*x)/(16-15*x)};

\addplot[
    black,
    thin,
    dotted,
    domain=0:1
]
{0.5};

\addplot[
    black,
    thin,
    dashdotted,
    domain=0:1
]
{2*(1-x)};

\addplot[
    black,
    very thick,
    solid,
    domain=0:1
]
{2-x};

\end{axis}
\end{tikzpicture}

\caption{Example 1: Robust profit as a function of \(\lambda\)}
\label{fig:loglinear-profits}
\end{figure}
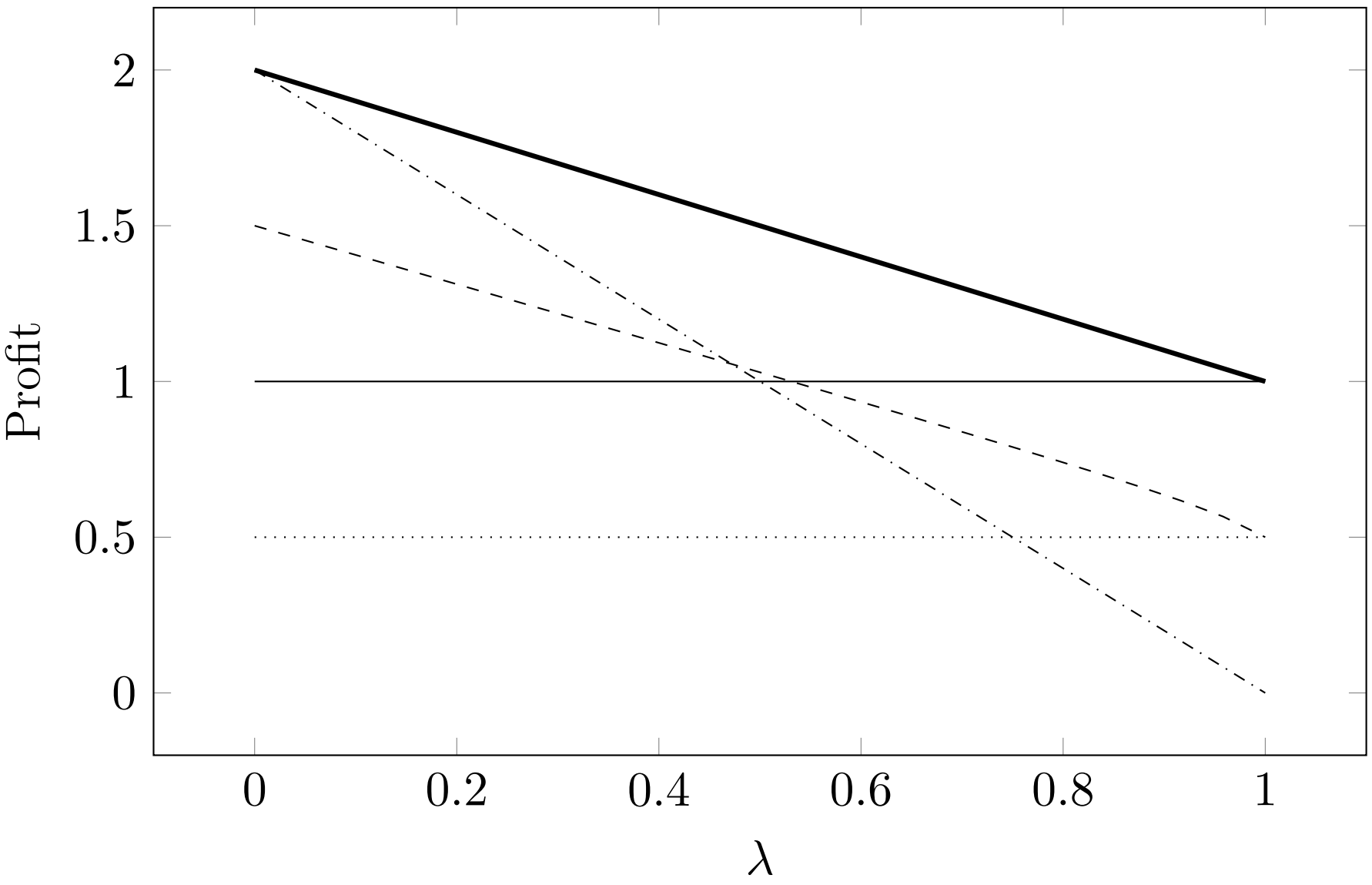

Figure \ref{fig:loglinear-profits} compares the robust profit generated by
each profile with the correctly specified benchmark.

\begin{itemize}
    \item \textbf{Very thick solid line:} Correctly specified profit
    \(2-\lambda\), generated by the separating profile \((1,2)\).

    \item \textbf{Solid thin line:} Robust profit from \((2,2)\) under
    misspecification.

    \item \textbf{Dashed thin line:} Supremum of robust profit under
    separation.

    \item \textbf{Dotted thin line:} Robust profit from \((1,1)\) under
    misspecification.

    \item \textbf{Dash-dotted thin line:} Robust profit from \((0,2)\) under
    misspecification.
\end{itemize}

\begin{result}\label{linmisresult}
\textbf{Log-Linear Misspecification Model.}
For every \(\lambda\in(0,1)\), the monopolist's optimal robust profit under
log-linear misspecification is strictly lower than its optimal profit under
correct specification:
\[
\Pi^{\mathrm{pBNE}}<\Pi^*.
\]

Moreover, if
\[
\lambda
>
\frac{45-\sqrt{233}}{56},
\]
the monopolist's optimal robust consumption profile is
\[
\mathbf m=(2,2).
\]
Thus, when the proportion of low-type consumers is sufficiently large, the
monopolist abandons screening and sells the high-quality product to both
types. Under correct specification, by contrast, the separating profile
\((1,2)\) is optimal for every \(\lambda\in(0,1)\).
\end{result}

Result \ref{linmisresult} establishes two effects of log-linear
misspecification. First, the monopolist earns less than under correct
specification for every type distribution. Second, misspecification changes
the form of the optimal allocation.

Under correct specification, the monopolist can charge the low type \(1\) for
product \(1\) and the high type \(2\) for product \(2\). Separation therefore
generates
\[
2-\lambda>1
\]
for every \(\lambda\in(0,1)\), whereas pooling both types on product \(2\)
generates only \(1\). Hence, pooling is never optimal in the correctly
specified benchmark.

Under misspecification, robust separation requires lowering the price of
product \(1\) to \(1/2\) in order to eliminate the coexisting profile
\((0,1)\). As the proportion of low types increases, this loss on sales to
low-type consumers becomes increasingly costly. By contrast, under
\((2,2)\), the fitted parameter \(\theta^*_{(2,2)}=1/2\) correctly matches
both observed utilities, allowing the monopolist to sell product \(2\) to
every consumer at price \(1\). Once low types are sufficiently numerous, the
monopolist therefore prefers to give up screening and pool both types on the
high-quality product.

\paragraph{Two Driving Forces Determining Whether a Monopolist Can Gain.}

The separating profile \((1,2)\) illustrates two forces governing the profit
effect of misspecification.

\textbf{First, the relative incentive-compatible markup matters.}
Consider the separating profile \((1,2)\). The largest possible difference
between the two prices, if the monopolist could fully extract the perceived
utilities associated with the allocated products, is
\[
\hat u(2,2)-\hat u(1,1).
\]
Incentive compatibility may prevent the monopolist from capturing this entire
difference. The high type's IC constraint instead limits the price markup to
\[
p_2-p_1
\leq
\hat u(2,2)-\hat u(1,2).
\]
The relevant comparison is therefore not simply the absolute size of the IC
markup, but the fraction of the perceived utility difference that can be
captured:
\[
\frac{
\hat u(2,2)-\hat u(1,2)
}{
\hat u(2,2)-\hat u(1,1)
}.
\]

Under correct specification, the perceived utilities associated with the
allocated products are
\[
u^*(1,1)=1
\qquad\text{and}\qquad
u^*(2,2)=2.
\]
Moreover,
\[
u^*(1,2)=u^*(1,1)=1.
\]
Consequently, the monopolist can capture the entire difference between the
two perceived utilities:
\[
\frac{
u^*(2,2)-u^*(1,2)
}{
u^*(2,2)-u^*(1,1)
}
=
\frac{2-1}{2-1}
=
1.
\]
Indeed, the correctly specified prices \((p_1,p_2)=(1,2)\) extract the full
utility of both types.

Under log-linear misspecification, the perceived utilities associated with
the allocated products are
\[
\hat u_{\theta^*_{(1,2)}}(1,1)
=
\theta^*_{(1,2)}
\qquad\text{and}\qquad
\hat u_{\theta^*_{(1,2)}}(2,2)
=
4\theta^*_{(1,2)}.
\]
The total difference between them is therefore
\[
4\theta^*_{(1,2)}-\theta^*_{(1,2)}
=
3\theta^*_{(1,2)}.
\]
However, the high type perceives product \(1\) to be worth
\[
\hat u_{\theta^*_{(1,2)}}(1,2)
=
2\theta^*_{(1,2)}.
\]
Its IC constraint therefore limits the markup to
\[
4\theta^*_{(1,2)}-2\theta^*_{(1,2)}
=
2\theta^*_{(1,2)}.
\]
The monopolist can consequently capture only
\[
\frac{
2\theta^*_{(1,2)}
}{
3\theta^*_{(1,2)}
}
=
\frac23
\]
of the perceived utility difference between the allocated products.

Although the absolute IC markup
\(2\theta^*_{(1,2)}\) is greater than the correctly specified markup \(1\),
this comparison is misleading because the misspecified model also generates
a larger perceived utility difference,
\(3\theta^*_{(1,2)}\). Relative to the perceived surplus available for
extraction, the monopolist captures strictly less under misspecification.
The remaining
\(\theta^*_{(1,2)}\) is left to the high type as information rent.

\textbf{Second, the dispersion in perceived utilities matters.}
Under the separating profile, low types purchase product \(1\) and high types
purchase product \(2\). Their true utilities are
\[
\bigl(u^*(1,1),u^*(2,2)\bigr)
=
(1,2),
\]
whereas the subjective model predicts
\[
\left(
\hat u_\theta(1,1),
\hat u_\theta(2,2)
\right)
=
(\theta,4\theta).
\]
Consumers therefore choose \(\theta\) by solving
\[
\min_{\theta\in\Theta}
\left\{
\lambda(1-\theta)^2
+
(1-\lambda)(2-4\theta)^2
\right\}.
\]

At first glance, it may seem that the fitted value should simply lie somewhere
between \(1/2\), which fits the high type perfectly, and \(1\), which fits the
low type perfectly. However, the quadratic fitting problem places a strong
force on \(\theta\) towards \(1/2\).

To see why, begin from \(\theta=1\). A small reduction in \(\theta\) worsens
the low-type prediction by the same amount, but moves the high-type prediction
\(4\theta\) four times as far towards its true value \(2\). Moreover, because
the prediction errors are squared, the sensitivity of the high-type term to
\(\theta\) is governed by \(4^2=16\), whereas that of the low-type term is
governed by \(1^2=1\). The fitting problem therefore gives much greater
effective weight to reducing the error in \(4\theta\).

The first-order condition makes this asymmetry explicit:
\[
\lambda(1-\theta^*_{(1,2)})
=
4(1-\lambda)(4\theta^*_{(1,2)}-2).
\]
For example, when both types have equal mass, \(\lambda=1/2\), this becomes
\[
1-\theta^*_{(1,2)}
=
4(4\theta^*_{(1,2)}-2),
\]
giving
\[
\theta^*_{(1,2)}
=
\frac{9}{17}
\approx
0.529.
\]
Thus, even when the two types receive equal population weight, the fitted
scale lies very close to \(1/2\). The model almost matches the high type's
utility,
\[
4\theta^*_{(1,2)}
=
\frac{36}{17}
\approx
2.118,
\]
while substantially undervaluing the low type's utility,
\[
\theta^*_{(1,2)}
=
\frac{9}{17}
\ll
1.
\]

More generally, when the subjective model imposes greater dispersion between
the two perceived utilities, the prediction of the larger utility becomes
more sensitive to the common scale parameter. Under a quadratic fitting
criterion, this gives the fitting problem a stronger incentive to match the
larger utility closely, even at the cost of a substantial error in the
smaller utility.

This force lowers the perceived utility of product \(1\) for low types and
therefore restricts the price that can be charged to them under separation.
Near the limiting revenue-maximising prices for \((1,2)\), the coexistence
of \((0,1)\) forces the monopolist to lower this price further to \(1/2\).
Consequently, as low types become more numerous, robust separation becomes
less attractive and the monopolist eventually prefers to pool both types on
product \(2\).

Thus, the two forces play distinct roles. The dispersion in perceived
utilities determines the fitted scale and the perceived utility difference
available to the monopolist. The relative IC markup determines how much of
that difference can actually be translated into prices. In this example, the
quadratic fit already sacrifices the perceived utility of the low type in
order to fit the higher utility more closely, and the IC constraint then
prevents the monopolist from capturing the full perceived difference that
remains. Together with the presence of coexisting
pBNE profiles, this can make screening unprofitable and induce pooling that
never occurs in the correctly specified benchmark.

\subsection{Example 2: Minimum Misspecification Model}\label{minmis}

Consider \(M=\{0,1,2\}\) and \(V=\{1,2\}\), and let
\(\lambda:=\lambda_1\). Set the true utility to
\[
u^*(m,v)=mv.
\]

\paragraph{Misspecified model.}
Consumers believe that utility belongs to the minimum family
\[
\left\{
\hat u_\theta(m,v)
=
\theta\min\{m,v\}
:
\theta\in\Theta
\right\},
\]
where
\[
\Theta=[0,\overline{\theta}]
\]
and \(\overline{\theta}\geq2\). This is a regular single-template subjective
model, with \(\theta\) as its scale parameter and
\[
g(m,v)=\min\{m,v\}.
\]

Low-type consumers therefore believe that they obtain no additional utility
from purchasing the high-quality product, whereas their true utility
increases linearly with product quality.

This setting can model, for example, a household's purchase of kitchen tools.
An average household may believe that only professional chefs obtain
substantial additional value from high-end knives and therefore perceive no
benefit from purchasing one. In reality, a high-end knife may be considerably
more durable and efficient, substantially increasing its utility even for an
average household.

\noindent
\textbf{Comparative Profits.}

\begin{figure}
\begin{center}
\begin{tikzpicture}[scale=1.0]
\begin{axis}[
    width=12cm,
    height=8cm,
    xlabel={\(\lambda\)},
    ylabel={Profit},
]

\addplot[
    black,
    thin,
    solid,
    domain=0:1
]
{2};

\addplot[
    black,
    thin,
    dashed,
    domain=0:1
]
{((8-7*x)/(4-3*x))*(2-x)};

\addplot[
    black,
    thin,
    dotted,
    domain=0:1
]
{2-x};

\addplot[
    black,
    very thick,
    solid,
    domain=0:0.5
]
{4*(1-x)};

\addplot[
    black,
    very thick,
    solid,
    domain=0.5:1
]
{2};

\addplot[
    black,
    thin,
    dash pattern=on 5pt off 2pt on 1pt off 2pt,
    domain=0:1
]
{4*(1-x)};

\end{axis}
\end{tikzpicture}

\caption{Profit under minimum misspecification and correct specification}
\label{fig:minimum}

\end{center}
\end{figure}
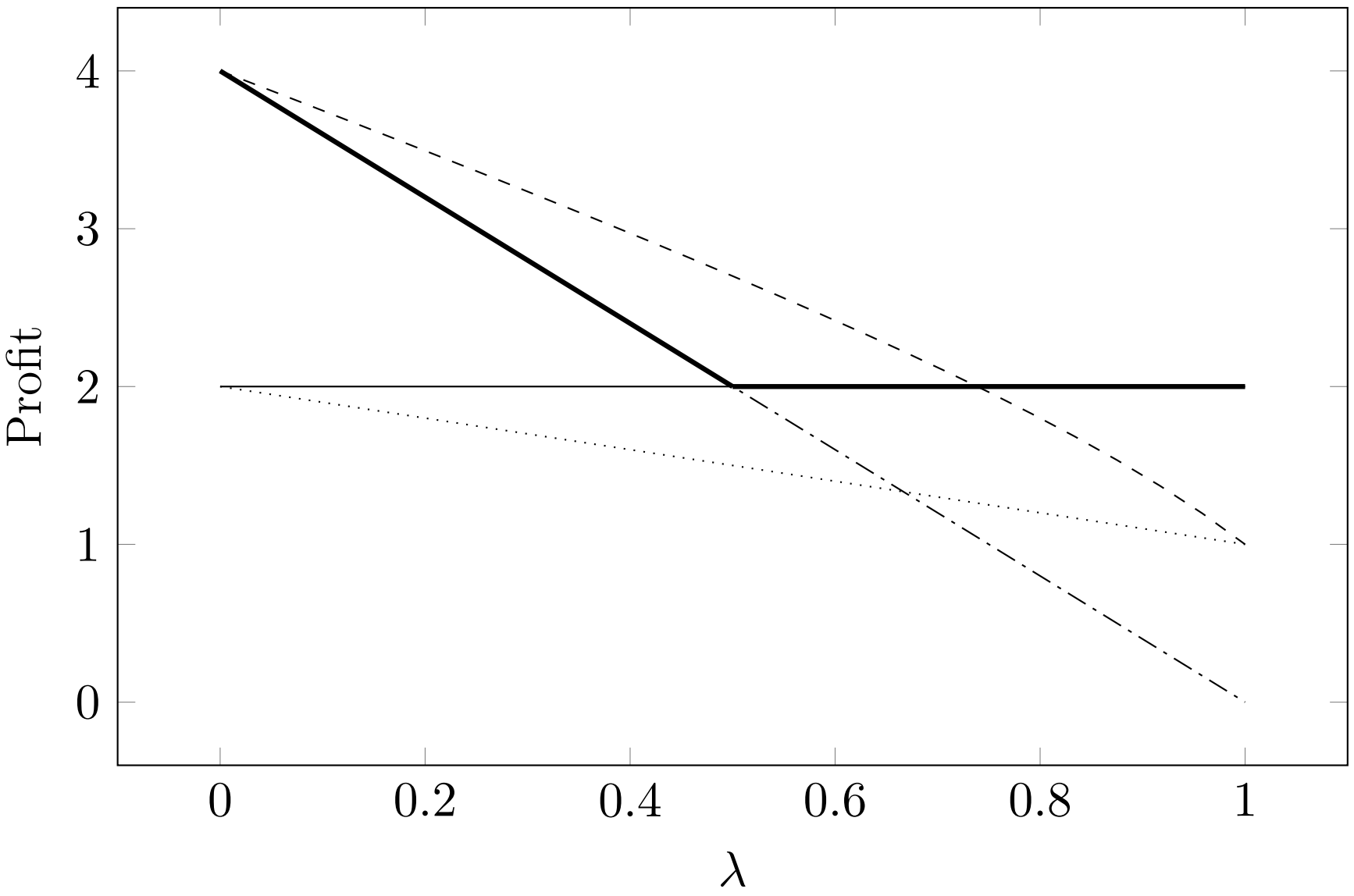

Figure \ref{fig:minimum} compares the profit generated by each profile with the correctly
specified benchmark.

\begin{itemize}
    \item \textbf{Very thick solid line:} Correctly specified profit
    \(\max\{2,4(1-\lambda)\}\).

    \item \textbf{Solid thin line:} Profit from \(\mathbf m=(2,2)\) under
    misspecification.

    \item \textbf{Dashed thin line:} Profit from \(\mathbf m=(1,2)\) under
    misspecification.

    \item \textbf{Dotted thin line:} Profit from \(\mathbf m=(1,1)\) under
    misspecification.

    \item \textbf{Dash-dotted thin line:} Profit from
\(\mathbf m=(0,2)\) under misspecification.
\end{itemize}

\begin{result}\label{minmisresult}
\textbf{Minimum Misspecification Model.}
For every
\[
\lambda
\in
\left(
0,
\frac{8-2\sqrt{2}}{7}
\right),
\]
the monopolist's optimal robust profit under misspecification is strictly
higher than its optimal profit under correct specification.
\end{result}

Unlike the log-linear misspecification model in
Section~\ref{linmis}, the monopolist can exploit consumers'
misspecification in this example. Under the separating profile
\(\mathbf m=(1,2)\), the fitting problem is
\[
\min_{\theta\in\Theta}
\left\{
\lambda(1-\theta)^2
+
(1-\lambda)(4-2\theta)^2
\right\}.
\]
The fitted parameter is
\[
\theta^*_{(1,2)}
=
\frac{8-7\lambda}{4-3\lambda}.
\]
Set \(p_1\) just below \(\theta^*_{(1,2)}\) and set \(p_2=2p_1\).
At these prices, whenever \(\theta\geq p_1\), low types choose product \(1\)
and high types choose product \(2\). If \(\theta<p_1\), both types stay out.
Under equal experimentation, the no-trade fit is
\((10-7\lambda)/(5-3\lambda)>\theta^*_{(1,2)}\), so both types would buy
under profile \((0,0)\). The perturbed fit under profile \((1,2)\) converges
to \(\theta^*_{(1,2)}>p_1\), so \((1,2)\) is the unique pBNE at these
prices. As \(p_1\) approaches \(\theta^*_{(1,2)}\), profit approaches
\((2-\lambda)\theta^*_{(1,2)}\), which exceeds the correctly specified
benchmark on the interval in Result~\ref{minmisresult}.

The unexpectedly high utility experienced by high types from product \(2\)
pushes up the fitted scale. This higher scale also raises the perceived
utility of product \(1\) for low types, allowing the monopolist to charge
them a higher price.

The profitability of this misspecification can be understood through the
same two forces identified in Example 1.

\textbf{First, the relative incentive-compatible markup matters.}
Under correct specification, the perceived utilities associated with the two
allocated products are
\[
u^*(1,1)=1
\qquad\text{and}\qquad
u^*(2,2)=4.
\]
The total difference between them is therefore
\[
u^*(2,2)-u^*(1,1)=3.
\]
However, the high type obtains utility
\[
u^*(1,2)=2
\]
from product \(1\). Its incentive constraint therefore limits the markup to
\[
u^*(2,2)-u^*(1,2)
=
4-2
=
2.
\]
Thus, under correct specification, the monopolist can capture only
\[
\frac{
u^*(2,2)-u^*(1,2)
}{
u^*(2,2)-u^*(1,1)
}
=
\frac23
\]
of the perceived utility difference between the allocated products.

Under the minimum misspecification model, the corresponding perceived
utilities are
\[
\hat u_{\theta^*_{(1,2)}}(1,1)
=
\theta^*_{(1,2)}
\qquad\text{and}\qquad
\hat u_{\theta^*_{(1,2)}}(2,2)
=
2\theta^*_{(1,2)}.
\]
Moreover,
\[
\hat u_{\theta^*_{(1,2)}}(1,2)
=
\hat u_{\theta^*_{(1,2)}}(1,1)
=
\theta^*_{(1,2)}.
\]
The high type therefore perceives no additional utility from product \(1\)
relative to the low type. Its IC constraint permits the markup
\[
2\theta^*_{(1,2)}
-
\theta^*_{(1,2)}
=
\theta^*_{(1,2)},
\]
which is exactly the full difference between the perceived utilities
associated with the allocated products. Hence, the monopolist captures the
fraction
\[
\frac{
\hat u_{\theta^*_{(1,2)}}(2,2)
-
\hat u_{\theta^*_{(1,2)}}(1,2)
}{
\hat u_{\theta^*_{(1,2)}}(2,2)
-
\hat u_{\theta^*_{(1,2)}}(1,1)
}
=
1.
\]
Unlike under correct specification, no part of this perceived utility
difference must be left to the high type as information rent.

\textbf{Second, the dispersion in perceived utilities matters.}
Under the separating profile, the true utilities generated by the two
purchases are
\[
\bigl(u^*(1,1),u^*(2,2)\bigr)
=
(1,4),
\]
whereas the subjective model predicts
\[
\left(
\hat u_\theta(1,1),
\hat u_\theta(2,2)
\right)
=
(\theta,2\theta).
\]
The subjective model therefore imposes less dispersion:
\[
\frac{\hat u_\theta(2,2)}
{\hat u_\theta(1,1)}
=
2
<
4
=
\frac{u^*(2,2)}
{u^*(1,1)}.
\]

At first glance, the fitted parameter may appear to be an unspecified
compromise between \(\theta=1\), which fits the low type perfectly, and
\(\theta=2\), which fits the high type perfectly. The quadratic fitting
problem, however, creates a strong force towards \(\theta=2\).

Starting from \(\theta=1\), a small increase in \(\theta\) worsens the
low-type prediction by that amount but moves the high-type prediction
\(2\theta\) twice as far towards its true value \(4\). Because the errors are
squared, the sensitivity of the high-type term to \(\theta\) is governed by
\(2^2=4\), whereas that of the low-type term is governed by \(1^2=1\).
The fitting problem therefore gives greater effective weight to reducing the
error in the larger utility.

The first-order condition is
\[
\lambda(\theta^*_{(1,2)}-1)
=
2(1-\lambda)(4-2\theta^*_{(1,2)}).
\]
For example, when \(\lambda=1/2\),
\[
\theta^*_{(1,2)}
=
\frac95
=
1.8.
\]
Thus, even when the two types have equal mass, the fitted scale lies much
closer to \(2\) than to \(1\). The model nearly matches the high type's true
utility,
\[
2\theta^*_{(1,2)}
=
\frac{18}{5}
=
3.6,
\]
while substantially overvaluing product \(1\) for the low type:
\[
\theta^*_{(1,2)}
=
\frac95
>
1.
\]

The smaller dispersion imposed by the subjective model therefore causes the
quadratic fit to raise the common scale in order to match the larger utility
more closely. This increase spills over to the smaller utility, allowing the
monopolist to charge the low type more than its true utility.

Together, the two forces work in the monopolist's favour. The quadratic fit
raises the low type's perceived utility from product \(1\), while
the subjective model allows the monopolist to capture the entire perceived
difference between them through the IC markup. As a result, misspecification
can generate prices above the correctly specified screening prices for both
types and raise the monopolist's profit above the correctly specified
benchmark.




\subsection{Example 3: Exponent Misspecification}
\label{overconfiexample}

Consider \(X=\{0,1,2\}\) and \(V=\{1,2\}\), and let
\(\lambda:=\lambda_1\).

\paragraph{True utility.}
True utility is
\[
u^*(m,v)
=
\begin{cases}
0, & m=0,\\
v, & m>0.
\end{cases}
\]
Thus, once a consumer purchases a positive product, utility depends only on
the consumer's type and not on product quality.

\paragraph{Misspecified model.}
Consumers believe that utility belongs to the exponent family
\[
\left\{
\hat u_\theta(m,v)
=
\theta m^v
:
\theta\in\Theta
\right\},
\]
where
\[
\Theta=[0,\overline{\theta}]
\]
and \(\overline{\theta}\geq2\). This is a regular single-template subjective
model, with \(\theta\) as its scale parameter and
\[
g(m,v)=m^v.
\]

Consumers therefore believe that utility is a power function of product
quality, with high types perceiving a particularly strong return to quality.
In reality, however, quality provides no additional utility once a positive
product is purchased.

Consider professional tennis players choosing rackets. They may
over-attribute their performance to racket quality, even though their skill
determines most of the outcome. Positive feedback from high-type buyers may
raise the fitted scale and thereby increase every consumer's perceived value
of a low-quality racket. Conversely, when high types purchase premium
rackets, their feedback may reveal the limited additional benefit of quality
and lower the fitted scale.

\bigskip
\noindent
\textbf{Comparative profits.}

\begin{figure}[ht]
\centering
\begin{tikzpicture}[scale=1.0]
\begin{axis}[
    width=12cm,
    height=7.5cm,
    xlabel={\(\lambda\)},
    ylabel={Profit},
    xmin=0,
    xmax=1,
    ymin=0.8,
    ymax=2.1
]

\addplot[
    black,
    thin,
    solid,
    domain=0:1
]
{1};

\addplot[
    black,
    thin,
    dashed,
    domain=0:1
]
{((8-7*x)*(4-3*x))/(16-15*x)};

\addplot[
    black,
    thin,
    dotted,
    domain=0:1
]
{2-x};

\addplot[
    black,
    very thick,
    solid,
    domain=0:0.5
]
{2-2*x};

\addplot[
    black,
    very thick,
    solid,
    domain=0.5:1
]
{1};

\addplot[
    black,
    thin,
    dash pattern=on 5pt off 2pt on 1pt off 2pt,
    domain=0:1
]
{2*(1-x)};
\end{axis}
\end{tikzpicture}

\caption{Profit under exponent misspecification and correct specification}
\label{fig:exponent}
\end{figure}
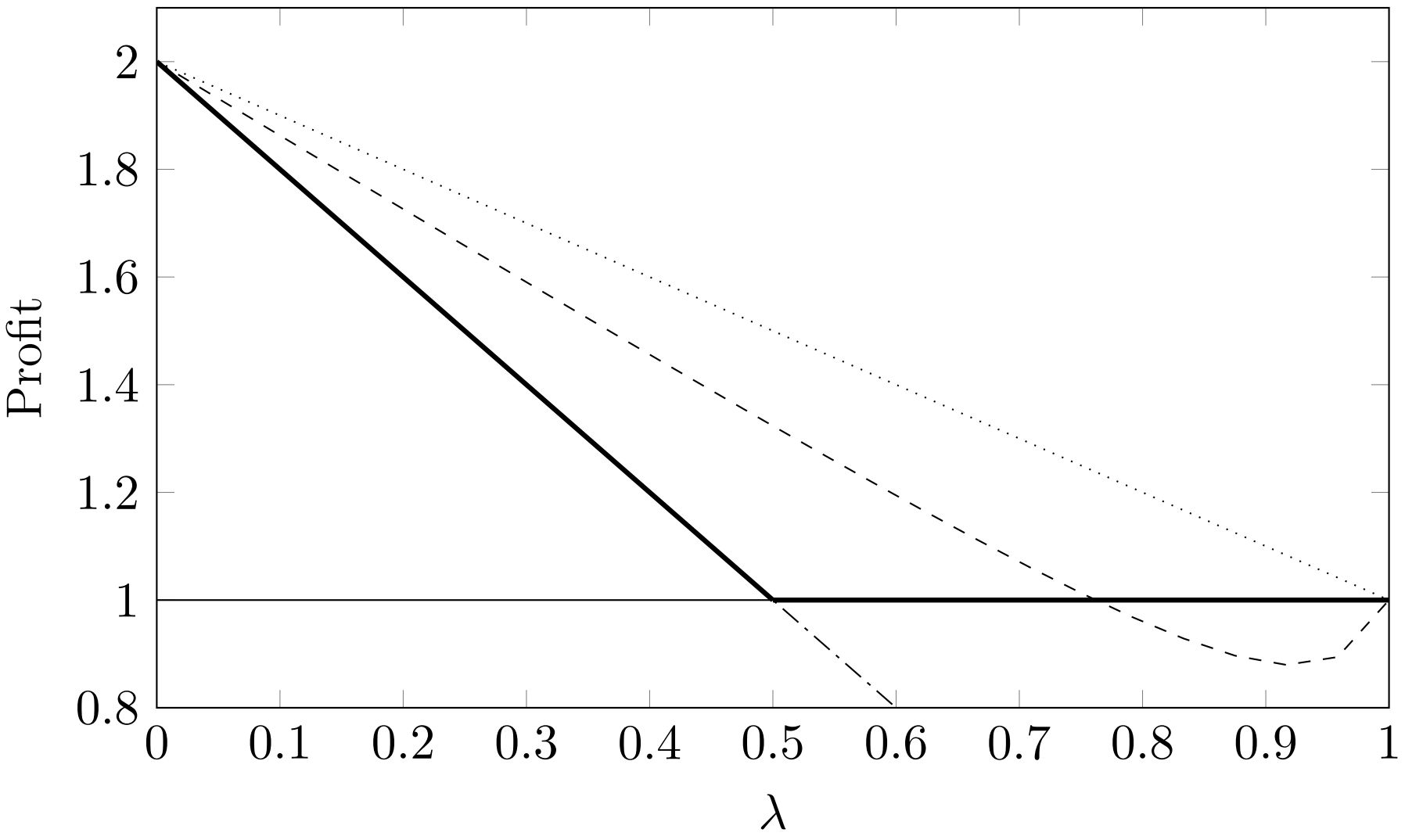

Figure~\ref{fig:exponent} plots each profit curve as a function of
\(\lambda\).

\begin{itemize}
    \item \textbf{Very thick solid line:} Correctly specified profit
    \(\max\{1,2(1-\lambda)\}\).

    \item \textbf{Solid thin line:} Robust profit from
    \(\mathbf m=(2,2)\).

    \item \textbf{Dashed thin line:} Upper bound on profit under separation.

    \item \textbf{Dotted thin line:} Robust profit from
    \(\mathbf m=(1,1)\).

    \item \textbf{Dash-dotted thin line:} Robust profit from
\(\mathbf m=(0,2)\).
\end{itemize}

\begin{result}[Exponent Misspecification]
\label{overconfiresult}
For every \(\lambda\in(0,1)\):
\begin{enumerate}[label=(\roman*)]
    \item the monopolist's optimal robust profit under misspecification
    strictly exceeds its optimal profit under correct specification; and

    \item the optimal consumption profile under misspecification is
    \(\mathbf m=(1,1)\), which is never strictly optimal under correct
    specification.
\end{enumerate}
\end{result}

Offer only product \(1\) at \(p_1=2-\lambda\). Both types have the same
perceived value for product \(1\), so they make the same choice. With equal
experimentation, the fitted value under profile \((0,0)\) or profile
\((1,1)\) is \(2-\lambda\) at every perturbation. Both types buy, so
profile \((1,1)\) is the unique pBNE at this price and yields
\[
\Pi_{(1,1)}^{\mathrm{pBNE}}
=
2-\lambda.
\]
If \(\lambda<1/2\), the correctly specified benchmark is
\(2(1-\lambda)\), and
\[
(2-\lambda)-2(1-\lambda)
=
\lambda
>
0.
\]
If \(\lambda\geq1/2\), the correctly specified benchmark is \(1\), and
\[
(2-\lambda)-1
=
1-\lambda
>
0.
\]
The limiting fit under profile \((1,1)\) caps the pooling price at
\(2-\lambda\) on any menu. Pooling on product \(2\) earns at most \(1\)
because the model fits both types' values for that product exactly.
Lemma~\ref{hightypeonlylemma} bounds profit from high-type-only sales by
the correctly specified benchmark. The participation and incentive
constraints give the dashed curve in Figure~\ref{fig:exponent} as an upper
bound on profit under separation. The difference is
\[
(2-\lambda)
-
\frac{(8-7\lambda)(4-3\lambda)}
{16-15\lambda}
=
\frac{6\lambda(1-\lambda)}
{16-15\lambda}
>
0.
\]
Hence, \((1,1)\) is optimal under misspecification for every
\(\lambda\in(0,1)\).

Misspecification is profitable because feedback from high types raises the
fitted scale under \((1,1)\). This increase spills over entirely to low
types, who consequently overvalue product \(1\) and are willing to pay more
than their true utility. The result can again be understood through the two
driving forces.

\textbf{First, the relative incentive-compatible markup matters.}
Consider first the possibility of screening consumers through the profile
\((1,2)\).

Under correct specification, the utilities associated with the two allocated
products are
\[
u^*(1,1)=1
\qquad\text{and}\qquad
u^*(2,2)=2.
\]
The difference between them is \(1\). However, the high type obtains the same
true utility from either positive product:
\[
u^*(1,2)=u^*(2,2)=2.
\]
The high type's IC constraint therefore permits no positive markup for the
high-quality product:
\[
u^*(2,2)-u^*(1,2)=0.
\]
Thus, under correct specification, the monopolist can capture none of the
utility difference between the allocated products through the IC markup:
\[
\frac{
u^*(2,2)-u^*(1,2)
}{
u^*(2,2)-u^*(1,1)
}
=
0.
\]

Under exponent misspecification, the perceived utilities associated with the
allocated products are
\[
\hat u_{\theta^*_{(1,2)}}(1,1)
=
\theta^*_{(1,2)}
\qquad\text{and}\qquad
\hat u_{\theta^*_{(1,2)}}(2,2)
=
4\theta^*_{(1,2)}.
\]
The total perceived difference is therefore
\(3\theta^*_{(1,2)}\). Since
\[
\hat u_{\theta^*_{(1,2)}}(1,2)
=
\theta^*_{(1,2)},
\]
the high type's IC constraint permits the markup
\[
\hat u_{\theta^*_{(1,2)}}(2,2)
-
\hat u_{\theta^*_{(1,2)}}(1,2)
=
3\theta^*_{(1,2)}.
\]
The monopolist can therefore capture the entire perceived difference:
\[
\frac{
\hat u_{\theta^*_{(1,2)}}(2,2)
-
\hat u_{\theta^*_{(1,2)}}(1,2)
}{
\hat u_{\theta^*_{(1,2)}}(2,2)
-
\hat u_{\theta^*_{(1,2)}}(1,1)
}
=
1.
\]

Under correct specification, quality screening yields no markup. Under
misspecification, the high type's incentive constraint allows a markup as
large as the full perceived utility difference at the separating fit.

\textbf{Second, the dispersion in perceived utilities matters.}
Under the optimal pooling profile \((1,1)\), the fitting problem is
\[
\min_{\theta\in\Theta}
\left\{
\lambda(1-\theta)^2
+
(1-\lambda)(2-\theta)^2
\right\}.
\]
Both types purchase product \(1\), and the subjective model assigns the same
utility \(\theta\) to both purchases. The fitted parameter is therefore
\[
\theta^*_{(1,1)}
=
2-\lambda
\in
(1,2).
\]
Feedback from the high type raises the common fitted scale above the low
type's true utility. Since this same scale determines the low type's
perceived utility,
\[
\hat u_{\theta^*_{(1,1)}}(1,1)
=
\theta^*_{(1,1)}
>
1
=
u^*(1,1),
\]
the monopolist can charge
\[
p_1
=
\theta^*_{(1,1)}
=
2-\lambda
\]
to every consumer.

The high type's greater experienced utility is therefore absorbed entirely through an increase in the common scale, which simultaneously raises the low type's perceived utility.

By contrast, under the separating profile \((1,2)\), the subjective model now imposes substantially greater dispersion than the true model. Consumers solve
\[
\min_{\theta\in\Theta}
\left\{
\lambda(1-\theta)^2
+
(1-\lambda)(2-4\theta)^2
\right\},
\]
giving
\[
\theta^*_{(1,2)}
=
\frac{8-7\lambda}{16-15\lambda}.
\]
As in Example 1, the sensitivity of \(4\theta\) causes the quadratic fit to
prioritize the high type's experienced utility. The fitted scale is pulled
towards \(1/2\), causing the model to undervalue product \(1\) for the low
type.

The dispersion force therefore favours pooling on product \(1\) over
separation. Under pooling, high-type feedback raises the common perceived
utility and spills over fully to low types. Under separation, the excessive
dispersion imposed by the subjective model instead pushes down the fitted
scale and reduces the perceived utility of the low-quality product.

This example illustrates the reverse of Example 1. Correct specification
provides no profitable IC markup from quality screening, while exponent
misspecification permits the full perceived difference to be captured.
More importantly, pooling removes the perceived dispersion between types,
allowing high-type feedback to raise the price paid by low types. The
monopolist consequently earns strictly more and pools both types on the
low-quality product for every non-degenerate type distribution.

\newpage
\subsection{Example 4: Two-Parameter Cobb--Douglas Misspecification}
\label{twoparameterexample}

Throughout this example, let \(M=\{0,1,2\}\), \(V=\{1,2\}\), and
\(\lambda:=\lambda_1\). Set the true utility to
\[
u^*(m,v)=\min\{m,v\}.
\]

As in Example 1, low-type consumers obtain no additional utility from
purchasing product \(2\), whereas high-type consumers obtain utility \(1\)
from product \(1\) and utility \(2\) from product \(2\).

\paragraph{Correctly specified benchmark.}
Under correct specification, the monopolist separates the two types by setting
\[
\mathbf p^*=(1,2).
\]
The resulting consumption profile is
\[
\mathbf m=(1,2),
\]
and profit per consumer is
\[
\Pi^*=2-\lambda.
\]

\paragraph{Misspecified model.}
Consumers believe that utility belongs to the two-parameter family
\[
\widehat U
=
\left\{
\hat u_{k,b}(m,v)
:
(k,b)\in\Theta
\right\},
\]
where
\[
\hat u_{k,b}(m,v)
=
\begin{cases}
0, & m=0,\\[3pt]
k m^b v^{1-b}, & m>0,
\end{cases}
\]
and
\[
\Theta=[0,2]\times[0,1].
\]

This is a regular subjective model with scale parameter \(k\) and shape
parameter \(b\). The parameter \(k\) determines the overall magnitude of
perceived utility, whereas \(b\) determines the relative importance assigned
to product quality and consumer type. When \(b=0\), consumers believe that
utility depends only on type. When \(b=1\), they believe that utility depends
only on product quality.

\paragraph{Weighted-KL minimisation under \(\mathbf m=(1,2)\).}
Consider the separating profile
\[
\mathbf m=(1,2).
\]
Without experimentation, the wKLD fitting problem is
\[
\min_{(k,b)\in\Theta}
\left\{
\lambda(1-k)^2
+
(1-\lambda)(2-2k)^2
\right\}.
\]
The on-path observations uniquely identify
\[
k^*_{(1,2)}=1,
\]
but the objective is independent of \(b\). Hence, the set of unperturbed
best-fitting parameters is
\[
\left\{
(1,b):b\in[0,1]
\right\}.
\]

The equilibrium observations therefore identify the scale of perceived
utility but do not identify the relative importance of quality and type.
The limiting value of \(b\) is instead selected by experimentation.

A low type who experiments with product \(2\) generates the observation
\[
u^*(2,1)=1,
\qquad
\hat u_{1,b}(2,1)=2^b.
\]
A high type who experiments with product \(1\) generates
\[
u^*(1,2)=1,
\qquad
\hat u_{1,b}(1,2)=2^{1-b}.
\]
Consequently, along the set of on-path minimisers, experimentation selects
\(b\) by minimising
\[
\lambda\eta_1^n(2^b-1)^2
+
(1-\lambda)\eta_2^n(2^{1-b}-1)^2.
\]

We now compare three vanishing experimentation paths.

\paragraph{Equal-rate experimentation.}
First, suppose
\[
\eta^n=(\delta_n,\delta_n),
\qquad
\delta_n\downarrow0.
\]
For this path, the perturbed loss, up to a factor of \(1/2\), equals the
unperturbed squared-error loss multiplied by \(1-2\delta_n\), plus
\(\delta_n B(k,b)\), where
\[
B(k,b)=\lambda(k2^b-1)^2+(1-\lambda)(k2^{1-b}-1)^2.
\]
On the set of unperturbed minimisers \(k=1\), the fitting problem for the
shape parameter is
\[
\min_{b\in[0,1]}
\left\{
\lambda(2^b-1)^2
+
(1-\lambda)(2^{1-b}-1)^2
\right\}.
\]
Let \(b_\lambda\) denote its solution. The first-order condition is
\[
\lambda 2^{b_\lambda}(2^{b_\lambda}-1)
=
(1-\lambda)
2^{1-b_\lambda}(2^{1-b_\lambda}-1).
\]
For every \(\lambda\in(0,1)\), the solution is unique and satisfies
\[
b_\lambda\in(0,1).
\]
In particular, when \(\lambda=1/2\), symmetry gives
\[
b_\lambda=\frac12.
\]

Comparing any perturbed minimiser \((k_n,b_n)\) with \((1,b_\lambda)\) shows
that the unperturbed loss tends to zero and that
\(B(k_n,b_n)\leq B(1,b_\lambda)\). Thus \(k_n\to1\), and uniqueness of the
minimiser of \(B(1,\cdot)\) gives \(b_n\to b_\lambda\). At \(k=1\), the
unperturbed loss has zero derivative in \(k\), while
\(\partial_k B(1,b)>0\) because \(2^b\) and \(2^{1-b}\) are both at least
one and at least one is strictly greater than one. The perturbed loss is
strictly convex in \(k\) for each \(b\), so every perturbed minimiser has
\(k_n<1\).

Under the limiting fit \((k,b)=(1,b_\lambda)\), the low type's perceived gain
from purchasing product \(2\) instead of product \(1\) is
\[
\hat u_{1,b_\lambda}(2,1)
-
\hat u_{1,b_\lambda}(1,1)
=
2^{b_\lambda}-1.
\]
The corresponding perceived gain for the high type is
\[
\hat u_{1,b_\lambda}(2,2)
-
\hat u_{1,b_\lambda}(1,2)
=
2-2^{1-b_\lambda}.
\]

For the low type to purchase product \(1\), individual rationality requires
\begin{equation}
\mathrm{IR}_{L}^{(1,2)}:\qquad
p_1
\leq
\hat u_{1,b_\lambda}(1,1)
=
1.
\label{eq:twoparameter-irl}
\end{equation}
The low type must strictly prefer product \(1\) to product \(2\), whereas the
high type may be indifferent because the tie-breaking rule selects product
\(2\). Hence,
\begin{align}
\mathrm{IC}_{L}^{(1,2)}:\qquad
p_2-p_1
&>
2^{b_\lambda}-1,
\label{eq:twoparameter-icl}
\\
\mathrm{IC}_{H}^{(1,2)}:\qquad
p_2-p_1
&\leq
2-2^{1-b_\lambda}.
\label{eq:twoparameter-ich}
\end{align}

For every \(b_\lambda\in(0,1)\),
\[
2^{b_\lambda}+2^{1-b_\lambda}<3,
\]
and therefore
\[
2^{b_\lambda}-1
<
2-2^{1-b_\lambda}.
\]
The strict gap between these bounds leaves room to satisfy both incentive
constraints with slack. Binding \eqref{eq:twoparameter-irl} and
\eqref{eq:twoparameter-ich} gives the limiting price vector
\[
\mathbf p^{\mathrm{lim}}_{(1,2)}
=
\left(
1,\,
3-2^{1-b_\lambda}
\right).
\]
At \(p_1=1\), the low type's perceived payoff from product \(1\) is negative
under every perturbed best-fitting belief because every perturbed minimiser
has \(k_n<1\).

For every sufficiently small \(t>0\), fix instead the price vector
\[
\mathbf p(t)=\left(1-t,\,3-2^{1-b_\lambda}-2t\right).
\]
At the limiting fit, the low type strictly prefers buying product \(1\) to
no purchase and both types strictly prefer their assigned product to the
other priced product. The high type's participation follows from monotonicity
in type and its strict preference for product \(2\) over product \(1\).
These strict preferences persist under the perturbed fits for all sufficiently
large \(n\), so \(\mathbf p(t)\) supports \((1,2)\) as a pBNE. Taking
\(t\downarrow0\) after establishing support at each fixed \(\mathbf p(t)\)
approaches the upper bound given by the limiting participation and incentive
constraints. Conditional on the separating profile being selected, the
profit supremum is
\[
\begin{aligned}
\pi^{\mathrm{equal}}_{(1,2)}
&=
\lambda
+
(1-\lambda)
\left(
3-2^{1-b_\lambda}
\right).
\end{aligned}
\]
This is strictly below the correctly specified benchmark because
\[
\Pi^*
-
\pi^{\mathrm{equal}}_{(1,2)}
=
(1-\lambda)
\left(
2^{1-b_\lambda}-1
\right)
>
0.
\]

Thus, equal-rate experimentation permits screening, but the monopolist charges
the high type less than under correct specification.

\paragraph{Low-type experimentation vanishes faster.}
Next, suppose
\[
\eta^n=(\delta_n^2,\delta_n).
\]
Experimental observations generated by high types receive asymptotically
greater weight than those generated by low types. The limiting fitting problem
therefore selects
\[
b^*=1,
\]
because this makes
\[
\hat u_{1,1}(1,2)=1=u^*(1,2).
\]

At this fit, both types perceive the same gain from product \(2\):
\[
\hat u_{1,1}(2,1)-\hat u_{1,1}(1,1)=1
\]
and
\[
\hat u_{1,1}(2,2)-\hat u_{1,1}(1,2)=1.
\]
The incentive constraints would therefore require
\[
p_2-p_1>1
\]
for the low type to choose product \(1\), but
\[
p_2-p_1\leq1
\]
for the high type to choose product \(2\). These conditions are incompatible,
so \((1,2)\) cannot be sustained as a pBNE relative to this experimentation
path.

\paragraph{High-type experimentation vanishes faster.}
Finally, suppose
\[
\eta^n=(\delta_n,\delta_n^2).
\]
Low-type experimental observations now receive asymptotically greater weight,
and the limiting fitting problem selects
\[
b^*=0.
\]
At this fit, consumers believe that utility depends only on type. Both types
therefore perceive no gain from purchasing product \(2\) instead of product
\(1\):
\[
\hat u_{1,0}(2,v)-\hat u_{1,0}(1,v)=0
\qquad
\text{for every }v\in V.
\]
The low-type and high-type incentive constraints become
\[
p_2-p_1>0
\qquad\text{and}\qquad
p_2-p_1\leq0,
\]
respectively. They are again incompatible, so \((1,2)\) cannot be sustained
as a pBNE relative to this experimentation path.

\begin{result}[Experimentation-dependent screening]
\label{twoparameterresult}
Under two-parameter Cobb--Douglas misspecification, the sustainability of the
separating profile \((1,2)\) depends on the vanishing experimentation path.

\begin{enumerate}[label=(\roman*)]
    \item Under equal-rate experimentation, the limiting fit satisfies
    \(b_\lambda\in(0,1)\), and the profile \((1,2)\) can be sustained. The
    supremum of profit conditional on this profile is approached by
    supporting prices converging to
    \[
    \left(
    1,\,
    3-2^{1-b_\lambda}
    \right),
    \]
    and is strictly below the correctly specified benchmark.

    \item If either type's experimentation rate vanishes one order faster
    than the other's, the limiting fit selects \(b=0\) or \(b=1\), and the
    profile \((1,2)\) cannot be sustained.
\end{enumerate}
\end{result}

\paragraph{Economic intuition.}
The two-parameter model separates the fitting of scale from the fitting of
shape. Under \((1,2)\), ordinary market feedback identifies \(k=1\), but it
provides no information about \(b\). The rare experimental observations
therefore determine how consumers perceive the relative importance of product
quality and consumer type.

When experimentation by the two types vanishes at the same rate, neither
type's experimental feedback dominates. The fitted value of \(b\) lies in the
interior of the parameter space, causing the high type to perceive a strictly
larger gain from quality than the low type. The monopolist can then separate
the two types, although the high type pays less than under correct
specification.

When one type's experimentation vanishes faster, the observations generated
by the other type dominate the selection of \(b\). The fitted parameter moves
to a boundary, and the two types perceive the same gain from quality. The
strict low-type incentive constraint and the weak high-type incentive
constraint then become incompatible. Thus, with more than one subjective
parameter, the relative rates of experimentation can determine both the price
used for screening and whether screening is possible at all.

\newpage
\subsection{Constant Models as Always-Winners}

The preceding examples suggest that greater dispersion in the misspecified model tends to reduce fitted utilities under a quadratic criterion. This indicates that whether the monopolist can outperform the rational benchmark ultimately depends on how flat the relevant subjective utility mapping is.

Call a misspecified model an \emph{always-winner} if its robust profit is at least the correctly specified benchmark for every admissible true utility for which the model is scale-rich on \(X\).

The next corollary uses constant true utility to test when a misspecified
model can beat the correctly specified benchmark.

\begin{corollary}\label{cor:constanttruth}
Suppose the regular subjective model is scale-rich on \(X\) and true utility
is constant on the positive-product cells:
\[
u^*(1,1)=u^*(2,1)=u^*(1,2)=u^*(2,2).
\]
Then \(\Pi^{\mathrm{pBNE}}\leq\Pi^*\).
\end{corollary}

\begin{proof}
Under correct specification, selling one product at the common true value
\(u^*(1,1)\) attains the benchmark. No trade yields zero, and
Lemma~\ref{hightypeonlylemma} bounds profit from high-type-only sales.

Suppose both types buy. For any template \(g_\gamma\), scale richness makes
both exact-fit scales feasible. The least-squares scale is a weighted
average of those scales, so it is feasible and is given by
\[
k=u^*(1,1)
  \frac{\lambda_1g_\gamma(m_1,1)+\lambda_2g_\gamma(m_2,2)}
       {\lambda_1g_\gamma(m_1,1)^2+\lambda_2g_\gamma(m_2,2)^2}.
\]
By Jensen's inequality, the weighted mean of the two fitted values,
\(k[\lambda_1g_\gamma(m_1,1)+\lambda_2g_\gamma(m_2,2)]\), is at most
\(u^*(1,1)\). This holds for every best-fitting parameter and hence for the
perceived values averaged over the equilibrium belief. The participation
constraints bound profit by that weighted mean.
\end{proof}

\begin{corollary}\label{cor:best-misspecified}
Suppose the regular subjective model is scale-rich on \(X\), experimentation
rates are equal across types at each perturbation, and every
\(\hat u\in\hat U\) satisfies
\[
\hat u(1,1)=\hat u(2,1)=\hat u(1,2)=\hat u(2,2).
\]
Then the monopolist can set a price to weakly beat the correctly specified
benchmark.
\end{corollary}

\begin{proof}
Write \(\lambda=\lambda_2\) and denote the true utility values by
\[
u^\ast(1,1)=a,\quad u^\ast(2,1)=b,\quad u^\ast(1,2)=c,\quad u^\ast(2,2)=d.
\]
The correctly specified benchmark profit is bounded above by
\(\max\{b,\,a+\lambda(d-c),\,\lambda d\}\).

Offer only product \(2\). Write \(k\) for the common perceived value of the
positive products. Under both \((0,0)\) and \((2,2)\), equal experimentation
rates give the two types the same purchase probability at each perturbation.
The fit therefore minimises \(\lambda(k-d)^2+(1-\lambda)(k-b)^2\).
Scale richness makes the minimiser \(k^\ast=\lambda d+(1-\lambda)b\)
feasible. At price \(k^\ast\), both types buy at the tie, so \((2,2)\)
is the unique pBNE and earns \(k^\ast\).
The pooled profit is at least the benchmark upper bound.
\[
\lambda d+(1-\lambda)b \;\ge\; \max\{\, b,\ a+\lambda(d-c),\ \lambda d \,\}.
\]
The left-hand side is a convex combination of $d$ and $b$, so it dominates $b$ and $\lambda d$.
It remains to show
\[
\lambda d+(1-\lambda)b \ge a+\lambda(d-c)
\;\Longleftrightarrow\;
(1-\lambda)b \ge a-\lambda c
\;\Longleftrightarrow\;
\lambda c+(1-\lambda)b \ge a.
\]
By monotonicity, $b=u^\ast(2,1)\ge u^\ast(1,1)=a$ and $c=u^\ast(1,2)\ge a$, so the left-hand side
is a convex combination of two numbers weakly larger than $a$. Therefore
$\lambda c+(1-\lambda)b\ge a$, and the misspecified profit weakly exceeds the rational benchmark.
\end{proof}

\begin{proposition}[Constant models are always-winners]\label{prop:unique-constant}
Fix a regular subjective model and an experimentation path with equal
rates across types at each perturbation.
\begin{enumerate}[label=(\roman*)]
    \item If for all \(\misu\in\hat U\),
    \[
        \misu(1,1)=\misu(2,1)=\misu(1,2)=\misu(2,2),
    \]
    then \(\hat U\) is an always-winner.

    \item If the model is scale-rich on \(X\) and true utility is constant
    on the four positive-product cells, then the correctly specified
    benchmark weakly exceeds the monopolist's robust profit under \(\hat U\).
\end{enumerate}
\end{proposition}

\begin{proof}
Part (i) follows from Corollary~\ref{cor:best-misspecified}. Part (ii)
follows from Corollary~\ref{cor:constanttruth}.
\end{proof}

\section{Optimal Low-Quality Pooling}
\label{sec:optimal-low-quality-pooling}

The exponent model in Section~\ref{overconfiexample} illustrates how
misspecification can make pooling on product \(1\) optimal. The conditions
below also allow true utility to increase with quality. Recall that in a
single-template model, \(\hat u_k(m,v)=kg(m,v)\), where \(g\) is the fixed
template and \(k\) is the scale parameter.

\begin{proposition}[Optimal pooling on product \(1\)]
\label{prop:optimal-low-quality-pooling}
Given a single-template misspecified model that is scale-rich on \(X\)
and equal experimentation rates across types at each perturbation, let
\(r=g(1,2)/g(1,1)\geq 1\) and offer only product \(1\) at price
\[
p_1=\frac{\lambda_1u^*(1,1)+\lambda_2r\,u^*(1,2)}
          {\lambda_1+\lambda_2r^2}.
\]
\par\noindent
\begin{minipage}{\linewidth}
If all three conditions below hold,
\begin{enumerate}[label=(\roman*),ref=(\roman*),nosep]
    \item \label{cond:benchmark-price}
    \(p_1>\max\bigl\{\max\{u^*(1,1),\lambda_2u^*(1,2)\}
      +\lambda_2[u^*(2,2)-u^*(1,2)],\,u^*(2,1)\bigr\}\)
    \item \label{cond:premium-template}
    \(\dfrac{g(2,2)}{g(2,1)}\geq\dfrac{u^*(2,2)}{u^*(2,1)}\)
    \item \label{cond:separating-template}
    \(\dfrac{g(2,2)}{g(1,1)}
      \geq\dfrac{\lambda_1[u^*(1,1)+u^*(2,2)]}{p_1-\lambda_2u^*(2,2)}\)
\end{enumerate}
then this menu induces \((1,1)\) as the unique pBNE consumption profile and
attains \(\Pi^{\mathrm{pBNE}}=p_1>\Pi^*\).
\end{minipage}\par
\end{proposition}

\begin{proof}
Under correct specification, the inner maximum in condition
\ref{cond:benchmark-price} gives the best profit from offering only
product \(1\). The added term is the most the monopolist can earn in extra
profit by upgrading only high types to product \(2\).
The other term, \(u^*(2,1)\), is the highest price at which both types buy
product \(2\).
Thus condition \ref{cond:benchmark-price} gives \(p_1>\Pi^*\).

Offer \(M=\{0,1\}\) at the stated \(p_1\). With equal experimentation rates,
the fit under profile \((0,0)\) or profile \((1,1)\) at every positive
perturbation exactly matches the fit for profile \((1,1)\) without
perturbation, so perturbation shouldn't affect the final fit.
Simple algebra gives \(kg(1,1)=p_1\) at the fitted scale \(k\), so
\(kg(1,2)=rp_1\geq p_1\). Both types buy at this price, which supports
profile \((1,1)\) as a pBNE and rules out profile \((0,0)\).

Under \((0,1)\), the limiting fit matches the high type's true value of
product \(1\), giving the low type a perceived value of \(u^*(1,2)/r\).
The proposed price \(p_1\) is obviously below this perceived value, so the
low type would also buy. We have proved that \((1,1)\) is the unique pBNE on
this menu. It remains to show that pooling at \(p_1\) earns at least as much
as any other pBNE under misspecification.

On any menu supporting \((1,1)\), the low type's limiting valuation is
\(p_1\), which caps the pooling price. No trade yields zero, and
Lemma~\ref{hightypeonlylemma} bounds the
high-type-only profiles by \(\Pi^*\). Under \((2,2)\), condition
\ref{cond:premium-template} makes the exact-fit scale for the high type at
most that for the low type. The fitted scale lies between them, so pooling
profit is at most \(u^*(2,1)<p_1\). Under \((1,2)\), the two participation constraints
bound profit by \(k[\lambda_1g(1,1)+\lambda_2g(2,2)]\) at the fitted scale
\(k\). Writing \(R=g(2,2)/g(1,1)\), the least-squares fit gives the bound
\[
S=\frac{(\lambda_1+\lambda_2R)
        [\lambda_1u^*(1,1)+\lambda_2R\,u^*(2,2)]}
       {\lambda_1+\lambda_2R^2}.
\]
Expanding \((\lambda_1+\lambda_2R^2)(p_1-S)\) and using condition
\ref{cond:separating-template} gives a lower bound of
\(\lambda_1[p_1-\lambda_1u^*(1,1)]>0\). Thus the product-\(1\)-only menu
attains the global robust optimum.
\end{proof}

Condition \ref{cond:premium-template} captures the idea that high types
overestimate how much more they will get out of the high-quality product
than low types will. If high types find it disappointing, their feedback
pulls down the fitted scale and lowers what consumers are willing to pay.
For example, dedicated gamers may expect a jump from 60 to 120 frames per
second to transform the game and then find the improvement barely
noticeable. Players may take that feedback as a sign that the game itself
is less enjoyable than they thought, reducing what they would pay even for
the 60 fps version.

Under separation, casual gamers buy the 60 fps version and dedicated
gamers buy the 120 fps version. If the model expects the 120 fps purchase
to be worth much more, fitting dedicated gamers' experience can make the
60 fps version seem worth very little. Imagine a casual gamer reading a
Reddit comment from a professional player who says, ``The game looks great
at 120 fps, and it still feels mid.'' The professional player had
overestimated what a higher frame rate would add to the experience. The
casual gamer may take the comment as a sign that the lore is shallow or
the combat is dull, making the 60 fps version less appealing too. The
price gap can be large because
the basic price is low, while dedicated gamers' fitted value still caps
the premium price. Condition \ref{cond:separating-template} ensures that
the two groups' payments under separation add up to less than the seller
can earn by selling the 60 fps version to everyone.

In the exponent example, \(u^*(m,v)=v\) for either positive product. The two
template ratios are \(2\) and \(4\), and the corresponding lower bounds are
\(2\) and \(3\). Under equal-rate experimentation, the proposition gives
\(\Pi^{\mathrm{pBNE}}=2-\lambda_1>\max\{1,2\lambda_2\}\) for every
\(\lambda_1\in(0,1)\).
With equal type shares, changing only \(g(1,2)\) to \(6/5\) gives \(r=6/5\).
Both template inequalities still hold, and pooling earns \(85/61>1=\Pi^*\).

\section{Conclusion and Future Directions}
\label{sec:conclusion}

This paper studies monopoly pricing when consumers learn from market feedback
using a misspecified utility model. Because consumers observe satisfaction only
from products that are purchased, prices affect not only demand but also the
data used to estimate utility. The monopolist consequently faces an interaction
between pricing, consumer learning, and equilibrium selection.

The examples show that misspecification does not have a uniform effect on
profit. It may reduce profit by lowering consumers' fitted utilities or by
restricting the incentive-compatible markup available under separation.
However, it may also benefit the monopolist when feedback from consumers with
high realised utility raises the fitted value of products purchased by other
consumers. In particular, misspecification can make pooling on the low-quality
product profitable even though this allocation is never strictly optimal
under correct specification.

Two forces are central to these comparisons. The first is the
incentive-compatible markup implied by perceived utilities. Even when
misspecification raises consumers' willingness to pay, the monopolist can
extract the increase through screening only if the high type perceives a
sufficiently larger gain from quality than the low type. The second is the
dispersion of predicted utilities across the observation cells used in the
wKLD fit. Under a quadratic fitting criterion, a subjective model that imposes
greater dispersion than the true utility tends to fit some observations
downward, whereas a flatter model may allow high realised utility to raise the
common fitted scale.

Robust equilibrium selection introduces an additional consideration. A price
vector designed to support a profitable profile may also support another pBNE
profile associated with a different set of observations and a different fitted
belief. The monopolist must therefore account for these coexisting profiles
rather than evaluating prices only under the intended allocation. This is why
profiles that cannot themselves generate optimal profit may nevertheless
affect the monopolist's robust objective.

The two-parameter example shows that the experimentation path can also matter.
With more than one subjective parameter, equilibrium observations may identify
the overall scale of utility without identifying how utility responds to
product quality and consumer type. Rare experimental observations then select
the remaining parameter. As a result, the relative rates at which different
types experiment may determine the supporting prices and even whether a
separating profile exists. This role of experimentation is absent when the
on-path observations already identify the subjective parameter uniquely.

\paragraph{Experimentation with multidimensional models.}
The analysis also leaves open how equilibrium should be selected when the
subjective model contains several parameters and different experimentation
paths produce different limiting beliefs. One possibility is to require the
monopolist's prices to be robust across a class of vanishing experimentation
paths. Another is to endogenise experimentation by allowing its frequency to
depend on consumer type, prior experience, or the perceived cost of trying an
unfamiliar product. Either extension would clarify when the path dependence
identified in the two-parameter example has economically significant effects
on monopoly pricing.

\paragraph{Larger menus and mixed consumption.}
The present equilibrium definition restricts attention to pure consumption
profiles. In particular, the \(\max\arg\max\) tie-breaking rule assigns every
consumer of a given type to the highest product among their optimal choices.
Thus, if type \(v\) is indifferent between products \(2\) and \(3\), all
consumers of that type choose product \(3\). This is reflected in the strict
incentive constraint required for a type to select the lower product.
Consequently, mixed consumption is ruled out under the current definition.

A possible extension would enlarge the menu, for example to
\[
M=\{0,1,2,3\},
\]
and allow consumers of the same type to randomise across optimal products.
Low types might purchase product \(1\), while some high types purchase product
\(2\) and the remaining high types purchase product \(3\). Such an allocation
would require
\[
\bar u_\mu(2,2)-p_2
=
\bar u_\mu(3,2)-p_3,
\]
with both products belonging to the high type's set of optimal choices.

This extension may be economically relevant under misspecification. If high
types purchase both products \(2\) and \(3\), the observation cells
\[
(2,2)
\qquad\text{and}\qquad
(3,2)
\]
both receive non-vanishing weight in the wKLD objective. The resulting belief
may therefore differ from the belief generated when all high types purchase
only one product. Although mixed consumption is generally unnecessary in the
correctly specified two-type Mussa--Rosen benchmark, it may affect profit here
because it changes the market feedback used to fit the subjective model.

Studying this possibility would require extending the definition of pBNE to
include type-specific mixed strategies and making the fitted belief depend on
the resulting endogenous choice frequencies.

\divider

\bibliographystyle{apacite} 
\bibliography{ref}

\end{document}